\documentclass[aps,prb,reprint,superscriptaddress,longbibliography,amsmath,amssymb]{revtex4-2}
\usepackage[T1]{fontenc}
\usepackage{graphicx,bm,booktabs,microtype}
\usepackage{xcolor,xurl}
\usepackage[colorlinks,allcolors=blue!45!black]{hyperref}
\newcommand{\ang}{\text{\AA}}
\newcommand{\EF}{E_{\mathrm F}}
\newcommand{\Dspec}{\mathcal D}
\newcommand{\nn}{t_{\mathrm{nn}}}
\newcommand{\figwidth}{0.99\linewidth}
\begin{document}
\title{Interlayer coupling controls angular spectral reconstruction in twisted graphene}
\author{Vladislav Efremkin}
\affiliation{Center for Advanced Systems Understanding (CASUS), Conrad-Schiedt-Stra{\ss}e 20, 02826 G\"orlitz, Germany}
\affiliation{Helmholtz-Zentrum Dresden-Rossendorf (HZDR), Bautzner Landstra{\ss}e 400, 01328 Dresden, Germany}
\author{Thomas D. K\"uhne}
\email{tkuehne@cp2k.org}
\affiliation{Center for Advanced Systems Understanding (CASUS), Conrad-Schiedt-Stra{\ss}e 20, 02826 G\"orlitz, Germany}
\affiliation{Helmholtz-Zentrum Dresden-Rossendorf (HZDR), Bautzner Landstra{\ss}e 400, 01328 Dresden, Germany}
\affiliation{Institute of Artificial Intelligence, Technische Universit\"at Dresden, Helmholtzstra{\ss}e 10, 01069 Dresden, Germany}
\author{Emil Prodan}
\affiliation{Department of Physics, Yeshiva University, New York, New York 10016, USA}
\begin{abstract}
Reducing the separation between two graphene layers can make the electronic spectrum more sensitive to small rotations and less sensitive to larger ones. We use spin-polarized density functional theory to study a finite graphene patch above a periodic sheet of 5000 carbon atoms. We measure the first Wasserstein distance between the lower sheet's normalized $p_z$ spectra at different twist angles. Aligning the spectral centroids isolates changes in shape within 4~eV below the Fermi level. As the layer separation decreases from 2.55 to 2.20~\ang, the median distance over all 903 angle pairs falls by only 2.5\%. This small change masks a 59\% increase for rotations of $3^\circ$ and a 23\% decrease for rotations of $15^\circ$. Widening the window to 7~eV removes the reversal but preserves the stronger enhancement at small rotations. In a tight-binding model of two honeycomb disks with fixed boundaries, stronger interlayer hopping instead enhances the response nearly uniformly across well-sampled rotation increments.
\end{abstract}
\maketitle

\section{Introduction}

A change in twist angle modifies both the local registry of two graphene layers and the momentum mismatch of their Dirac cones. In the small-angle regime the competition between this mismatch and interlayer tunneling produces narrow bands~\cite{bistritzer2011}. Pressure changes the coupling at fixed twist~\cite{yankowitz2019}. Infrared spectroscopy under pressure resolves the resulting asymmetric repulsion of the intersecting bands~\cite{mou2026}. Calculations for the $30^\circ$ quasicrystal and for angle-dependent magic distances illustrate how strongly the effect of compression can depend on registry~\cite{yu2020,magic2025}. We test whether reducing the layer separation amplifies the spectral response to small and large rotations by the same factor.

Spectra plotted against twist angle can resemble those obtained by varying a magnetic flux~\cite{hofstadter1976,dean2013} or a geometric modulation~\cite{ni2019,rosa2021}. In a twisted bilayer, sliding one layer relative to the other introduces two periodic coordinates. Together they span a two-torus, the phason space of the bilayer. With two physical and two phason dimensions, spectral gaps can carry a second Chern number in addition to the weak first Chern numbers~\cite{rosa2021}. One can compute these invariants directly or seek their signatures in the integrated density of states (IDS). Gap labeling predicts how the IDS in a bulk gap varies with twist angle. Fitting this dependence constrains the topological invariants.

\begin{figure}[tb]
\centering
\includegraphics[width=\linewidth]{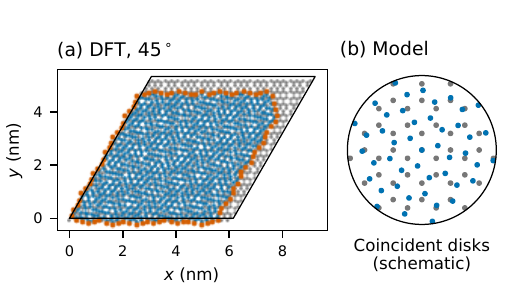}
\caption{Two geometries at $45^\circ$. (a) DFT cell with a periodic lower sheet (gray), an upper carbon patch (blue) and terminating hydrogen atoms (orange). The example has 1250 lower and 984 upper carbon atoms and 94 hydrogen atoms at a layer separation of 2.15~\ang. (b) Schematic of the TB disks with coincident centers. The calculation uses 1510 sites in each disk.}
\label{fig:geometry}
\end{figure}

Our original aim was to identify these invariants from first principles. We compare two geometries (Fig.~\ref{fig:geometry}). Spin-polarized density functional theory (DFT) resolves the orbital character of states in a periodic graphene sheet beneath a hydrogen-terminated patch whose boundary changes with twist. In the tight-binding (TB) model, two honeycomb disks rotate at fixed shape and site count.

Neither calculation reaches the system sizes needed to assign gap labels unambiguously from the IDS. The DFT spectra nevertheless show evidence of fractal structure and allow us to quantify how interlayer coupling changes the spectral flow with twist angle.

Both a rigid energy shift and a change in spectral shape can produce a large distance between two spectra. We distinguish them by comparing the projected DFT spectra before and after aligning their centroids. We also separate the size of a rotation from the mean twist angle about which it is made. Stronger hopping between the TB disks amplifies the response nearly uniformly. In the DFT cells, the enhancement depends strongly on the rotation increment.

\section{From projected states to spectral distances}

The lower sheet in each DFT cell spans $n_{\mathrm{cell}}\times n_{\mathrm{cell}}$ primitive cells, with $n_{\mathrm{cell}}=25$ or 50. We vary the twist angle $\theta$ from $30^\circ$ to $60^\circ$ in steps of $0.6^\circ$ and fix the separation $d$ between the carbon planes without relaxing the atomic positions. The shortest separations probe strong coupling and do not represent equilibrium structures at a specified pressure. Section~S1 of the Supplemental Material~\cite{SM} gives the cell vectors [Eq.~(S1)] and the variation in patch composition with twist (Fig.~S1).

We use CP2K~\cite{cp2k2020,cp2k2026,CP2KDynamics2026} with the Perdew--Burke--Ernzerhof exchange--correlation functional~\cite{pbe1996}. We combine Goedecker--Teter--Hutter pseudopotentials with molecularly optimized Gaussian basis sets~\cite{uzh2026}. We choose a single-zeta valence (SZV) basis to facilitate comparison with the TB model. Each carbon atom has one $p_z$ basis function, while the DFT calculation retains the $s$, $p_x$ and $p_y$ functions as well. We test the basis dependence at fixed pseudopotentials using a double-zeta valence basis with polarization (DZVP). We sample the $\Gamma$ point of each supercell. The geometry-dependent D3 dispersion correction~\cite{grimme2010} contributes to binding~\cite{lebedeva2017} but leaves the electronic potential unchanged at fixed positions. Section~S2 details the numerical settings and the selection of complete spectra in both spin channels.

Let $\varepsilon_{ms}$ be the Kohn--Sham energy of orbital $m$ in spin channel $s$ and $\EF$ the Fermi energy of that configuration. At fixed $(\theta,d)$ the projected density of states (DOS) is
\begin{equation}
 \begin{aligned}
 D_{\theta,d}(u)&=\sum_{m,s}w_{ms}\,G_\sigma\bigl(u-\varepsilon_{ms}+\EF\bigr),\\
 G_\sigma(v)&=\frac{\exp[-v^2/(2\sigma^2)]}{\sqrt{2\pi}\sigma}.
 \end{aligned}
 \label{eq:dos}
\end{equation}
Here $u=E-\EF$ is the energy relative to $\EF$, and the Gaussian $G_\sigma$ has standard deviation $\sigma=0.020/\sqrt{2}$~eV. Symmetric orthogonalization~\cite{lowdin1950} gives the weight $w_{ms}$ of each state on the lower-sheet $p_z$ orbitals [Sec.~S2A, Eq.~(S2)]. We sum both spin channels without occupation factors. Setting $w_{ms}=1$ for every state gives the total DOS over the energy range covered by both spins.

Our primary window $I=[-4,0]$~eV contains the prominent valence features of all series and lies within the energy range covered by both spin channels. At each angle we normalize the projected DOS over $I$ and form the cumulative fraction
\begin{equation}
 F_{\theta,d}(u)=
 \frac{\int_{-4\,\mathrm{eV}}^{u}D_{\theta,d}(v)\,dv}
      {\int_I D_{\theta,d}(v)\,dv},\qquad u\in I .
 \label{eq:cdf}
\end{equation}
For two angles $\theta$ and $\theta'$, the area between the cumulative curves equals the first Wasserstein distance between the normalized spectra~\cite{vallender1974}. We define this distance and its median over the distinct unordered pairs in an angle set $\Theta$ by
\begin{equation}
 \begin{aligned}
 W_d(\theta,\theta')&=\int_I\!|F_{\theta,d}(u)-F_{\theta',d}(u)|\,du,\\
 \Dspec(d)&=\underset{\theta,\theta'\in\Theta,\ \theta<\theta'}{\operatorname{median}}
 W_d(\theta,\theta').
 \end{aligned}
 \label{eq:distance}
\end{equation}
The distance is the minimum mean energy displacement needed to transform one normalized spectrum into the other. A rigid shift by $\Delta E$ costs $|\Delta E|$ if no weight crosses a window boundary. Because pairs can share a spectrum, the median describes the sampled angles rather than independent measurements. Section~S3 gives the discrete evaluation [Eqs.~(S3) and (S4)].

\section{Reconstruction in the graphene cells}

\begin{figure*}[t]
\centering
\includegraphics[width=\figwidth]{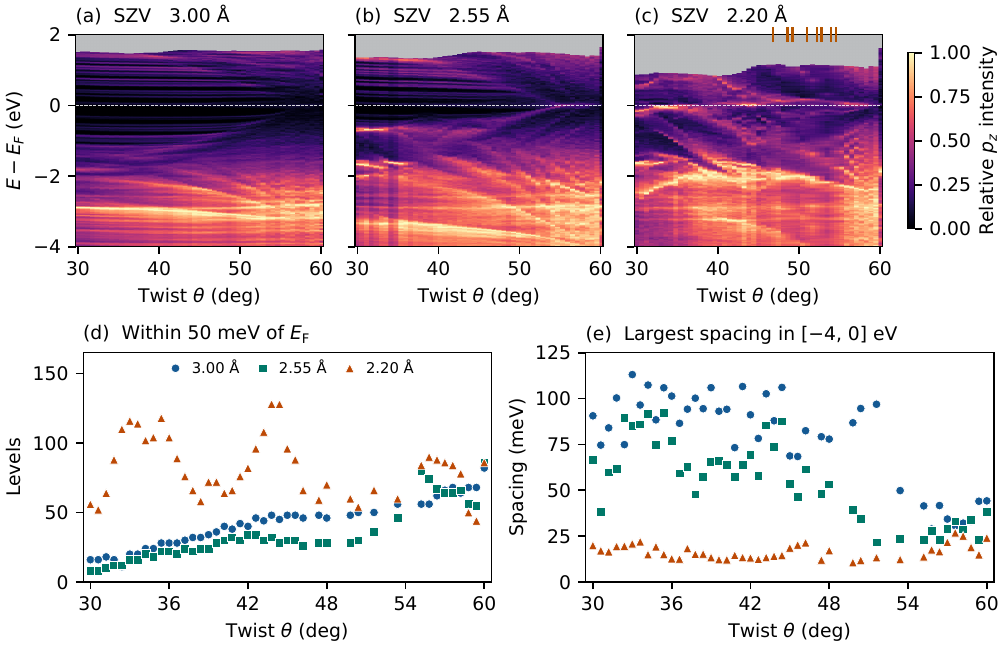}
\caption{DFT spectra of the $50\times50$ cells calculated with the SZV basis. (a)--(c) Lower-sheet $p_z$ weight summed over both spins and scaled to the visible maximum at each angle. Dashed lines mark $\EF$. Gray masks energies above $u_{\max}-4\sigma$, where $u_{\max}$ is the lower of the two spin cutoffs. Orange ticks mark columns interpolated only for display. (d) Number of levels in $(-50,50]$~meV relative to $\EF$. (e) Largest spacing between consecutive levels in $(-4,0]$~eV. Both panels use the unbroadened levels of both spins at the 43 common angles, without projection.}
\label{fig:maps}
\end{figure*}

At $d=3.00$~\ang, the dominant feature in the projected DFT spectra stays near $-3$~eV over much of the angular range (Fig.~\ref{fig:maps}). At 2.55~\ang, additional ridges appear at higher energies. At 2.20~\ang, the weight near $-2$~eV splits into branches that approach one another as the twist increases. Above $\EF$ the sampled energy range varies with twist and separation, so we show these states in the maps but exclude them from the distance analysis.

The unbroadened Kohn--Sham levels reveal changes that peak normalization obscures. At 2.20~\ang, more levels lie within 50~meV of $\EF$ than at either larger separation for 40 of the 43 common angles [Fig.~\ref{fig:maps}(d)]. At every common angle, the largest spacing in $(-4,0]$~eV is smaller at 2.20~\ang\ than at either larger separation. Its median falls from 86.8 to 57.7 to 15.2~meV as $d$ decreases from 3.00 to 2.55 to 2.20~\ang\ [Fig.~\ref{fig:maps}(e)]. These counts describe the entire cell (Sec.~S7A and Fig.~S8), whereas the projected spectra resolve the lower sheet [Fig.~S7(c,d)].

\begin{figure*}[t]
\centering
\includegraphics[width=\figwidth]{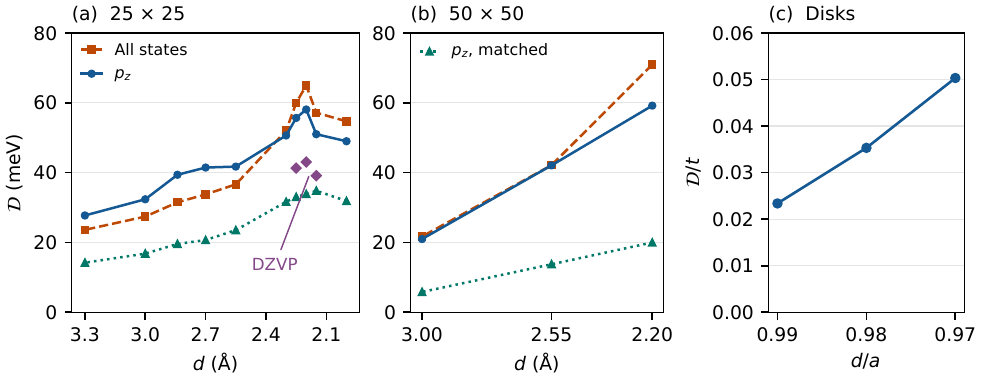}
\caption{Median pairwise spectral distance as the layers approach. (a,b) DFT results for the $25\times25$ and $50\times50$ cells, respectively. Blue circles use lower-sheet $p_z$ weights and orange squares count all states. Green triangles restrict the $p_z$ comparison to pairs whose upper-to-lower carbon count ratios differ by at most 0.01. These three curves use SZV. Purple diamonds in (a) show the DZVP comparison. (c) Distances between full, unbroadened TB spectra of the disks in units of the nearest-neighbor intralayer hopping $t=\nn$. Lines connect sampled distances.}
\label{fig:distances}
\end{figure*}

In the $50\times50$ DFT cells, the median distance $\Dspec(d)$ between Fermi-referenced $p_z$ spectra nearly triples as $d$ decreases from 3.00 to 2.20~\ang\ [Fig.~\ref{fig:distances}(b)]. The increase persists when we weight all states equally (Table~S1) or restrict the comparison to rotations of $0.6^\circ$ (Sec.~S3).

\subsection{Coverage and energy alignment}

Rotation changes both the local registry and the fraction of the lower sheet covered by the patch. We estimate coverage by $f_\theta=N_{\mathrm U}/N_{\mathrm L}$, where $N_{\mathrm U}$ and $N_{\mathrm L}$ count carbon atoms in the upper patch and lower sheet. Requiring $|f_\theta-f_{\theta'}|\leq0.01$ leaves 189 pairs with smaller spectral distances [Fig.~\ref{fig:distances}(b)]. This restriction also reduces the median rotation increment from $9.6^\circ$ to $1.8^\circ$, so it cannot isolate the effect of coverage. Subtracting the isolated sheet's DOS (Sec.~S6 and Fig.~S5) would still leave the contribution of the terminated patch [Eq.~(S6)].

To compare spectral shapes, we translate each normalized spectrum to a common centroid and retain its full translated support. As $d$ decreases from 2.55 to 2.20~\ang, the median $\Dspec_{\mathrm c}(d)$ of the centered distances $W_d^{\mathrm c}$ falls by only 2.5\% (Table~S1). This small change across all pairs masks a strong dependence on the rotation increment.

\subsection{Dependence on the rotation increment}

The 43 common twists yield 903 pairs. We group them by the positive rotation increment $\delta=\Delta\theta=\theta'-\theta$. With $\Theta_\delta=\{\theta\in\Theta\mid\theta+\delta\in\Theta\}$ we define
\begin{equation}
 \mathcal{W}_d(\delta)=\underset{\theta\in\Theta_\delta}{\operatorname{median}}
 W_d(\theta,\theta+\delta).
 \label{eq:increments}
\end{equation}
If compression merely amplified the angular response, $\mathcal{W}_d(\delta)$ would factor into an energy scale $A(d)$ and a common dimensionless function $g(\delta)$. The ratio of the Fermi-referenced medians
\begin{equation}
 R_{\mathrm F}(\delta)=\frac{\mathcal{W}_{2.20\,\ang}(\delta)}
                   {\mathcal{W}_{2.55\,\ang}(\delta)}
 \label{eq:ratio}
\end{equation}
would then be independent of $\delta$. Replacing $W_d$ by $W_d^{\mathrm c}$ in Eq.~\eqref{eq:increments} gives the centered median $\mathcal W_d^{\mathrm c}$ and the corresponding ratio $R_{\mathrm c}$.

\begin{figure*}[t]
\centering
\includegraphics[width=\figwidth]{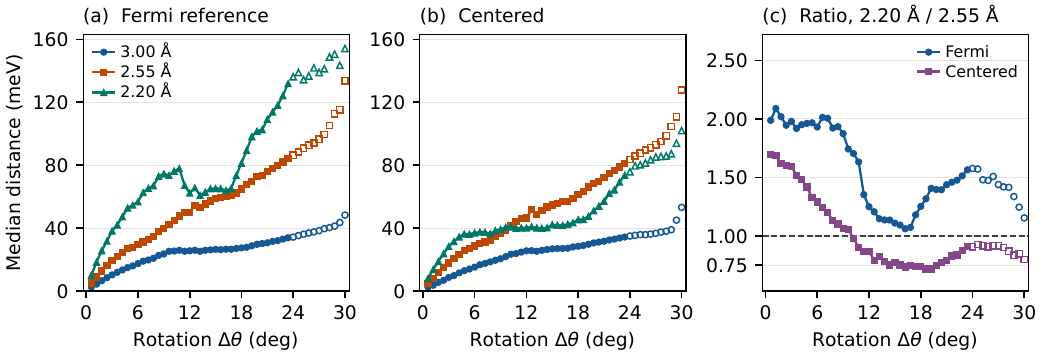}
\caption{Angular response of the DFT spectra for the $50\times50$ cells with the SZV basis. Median distances between lower-sheet $p_z$ spectra at each rotation increment (a) relative to $\EF$ and (b) after alignment of the spectral centroids. Colors in (a) and (b) denote the same separations. (c) Ratios of the medians at 2.20 and 2.55~\ang\ for the Fermi reference ($R_{\mathrm F}$) and the common centroid ($R_{\mathrm c}$). The dashed line marks equal distances. Filled symbols represent at least ten pairs. Open symbols show the more sparsely sampled increments, down to one pair at $30^\circ$.}
\label{fig:rotation}
\end{figure*}

With the Fermi reference, compression enhances the response at both $3^\circ$ and $15^\circ$, but by very different factors. The median nearly doubles at $3^\circ$ ($R_{\mathrm F}=1.98$) and increases by only 11\% at $15^\circ$ [Fig.~\ref{fig:rotation}(a,c)]. The ratio rises again at larger increments. A single amplitude cannot describe this dependence.

After centering, the two increments give opposite responses [Fig.~\ref{fig:rotation}(b,c)]. At $3^\circ$ the median increases from 17.8 to 28.4~meV. At $15^\circ$ it decreases from 54.7 to 42.1~meV. The centroid shifts explain why this decrease is absent in the Fermi reference. For each pair, the absolute difference between the two centroids is a lower bound on $W_d(\theta,\theta')$. At $15^\circ$ the median of this bound rises from 31.1 to 55.1~meV, exceeding the centered median at 2.20~\ang. The centroid shift and the centered distance are not additive.

The reversal persists when we compare the two increments at the same eleven mean twists or omit any one twist from the sample [Table~S2 and Sec.~S4, Eq.~(S5)]. Widening the window to $[-7,0]$~eV changes the result at $15^\circ$. Compression then enhances the response at both increments, but the enhancement remains stronger at $3^\circ$.

\begin{figure*}[t]
\centering
\includegraphics[width=\figwidth]{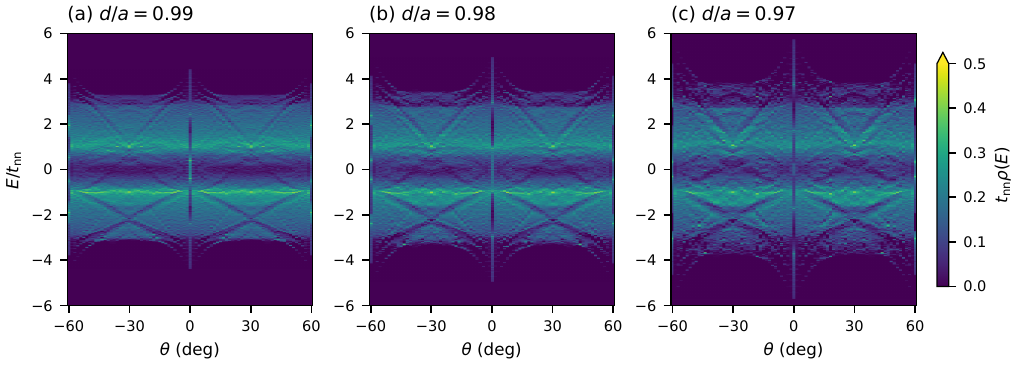}
\caption{TB spectra of coincident disks for $\xi/a=0.03$. The color represents the DOS per site $\rho$ in units of $1/\nn$, clipped at $0.5/\nn$. Each positive angle is reflected by layer exchange. The quantitative comparison in Fig.~\ref{fig:distances}(c) uses only $30^\circ$ to $60^\circ$, once each, and requires no display broadening.}
\label{fig:model}
\end{figure*}

\subsection{Cell size and orbital basis}

In the $25\times25$ cells, both bases give a larger Fermi-referenced distance at 2.20~\ang\ than at 2.25 or 2.15~\ang\ [Fig.~\ref{fig:distances}(a)]. The difference between bases at 2.20~\ang\ (58.1 versus 43.0~meV) exceeds the variation across these three separations. The survey therefore does not locate the maximum precisely. Section~S5 shows the spectra for the full SZV series (Fig.~S3) and the comparison with DZVP (Fig.~S4).

For a direct size comparison we use the same 43 twists in all six SZV series at 3.00, 2.55 and 2.20~\ang\ (Sec.~S3). Both sizes show the reversal after centering. For $n_{\mathrm{cell}}=25$ and 50, respectively, $R_{\mathrm c}$ is 1.50 and 1.59 at $3^\circ$ but 0.89 and 0.77 at $15^\circ$ [Fig.~S2(a)]. The different patch coverages preclude a bulk extrapolation.

\section{TB disks with fixed boundaries}

To vary the twist at fixed boundaries, we rotate one honeycomb disk relative to an identical disk about the axis through their central sites. Each disk has radius $R=25a$, where $a$ is the nearest-neighbor distance. For distinct sites $i$ and $j$ at distance $r_{ij}$ we set $H_{ij}=t_0\exp(-r_{ij}/\xi)$ with positive prefactor $t_0$ and decay length $\xi$. The diagonal vanishes [Eqs.~(S7) and (S8)]. In units of the nearest-neighbor intralayer hopping $t=\nn=t_0\exp(-a/\xi)$ the strongest interlayer hopping is
\begin{equation}
 \frac{t_\perp}{\nn}=\exp[(a-d)/\xi].
 \label{eq:coupling}
\end{equation}
The central sites attain this bound at every angle. For $\xi/a=0.03$, reducing $d/a$ from 0.99 to 0.98 and 0.97 raises the ratio from 1.40 to 1.95 and 2.72. Varying $\xi$ instead changes both intra- and interlayer hoppings (Fig.~S6).

The disk spectra develop more pronounced angular structure as $t_\perp/\nn$ increases (Fig.~\ref{fig:model}). Our primary DFT comparison uses projected spectra in a finite window. For the TB disks we weight all levels equally. With the same number of levels at each twist, the optimal pairing matches levels of equal rank. For disks of radius $R$ let $M_R$ be the total number of sites and $\lambda_j(\theta,d)$ the eigenvalues in ascending order. The full-spectrum distance is
\begin{equation}
 W_d^{\mathrm{TB}}(\theta,\theta')=
 \frac{1}{M_R}\sum_{j=1}^{M_R}
 \bigl|\lambda_j(\theta,d)-\lambda_j(\theta',d)\bigr|.
 \label{eq:tb}
\end{equation}
For $R=25a$ we have $M_R=3020$. The 21 angles from $30^\circ$ to $60^\circ$ in steps of $1.5^\circ$ give 210 pairs. As $d/a$ decreases from 0.99 to 0.98 to 0.97, the median distance rises from 0.0234 to 0.0353 to 0.0503 in units of $\nn$ [Fig.~\ref{fig:distances}(c)]. Without interlayer hopping, the spectrum is independent of twist [Sec.~S7, Eqs.~(S9) and (S10)]. Figure~S7(a,b) shows how coupling redistributes the states relative to this limit.

Reducing $d/a$ from 0.98 to 0.97 increases $t_\perp$ by a factor $\exp(1/3)\simeq1.40$. For increments with at least ten pairs the median distances increase by factors of 1.38 to 1.55 [Fig.~S2(b)]. Interlayer hopping alone can therefore produce a nearly uniform enhancement at fixed site count. A quantitative comparison with the DFT results would also have to account for the different spectral windows and weights, orbital directionality, charge redistribution and edge termination.

\begin{figure*}[t]
\centering
\includegraphics[width=\figwidth]{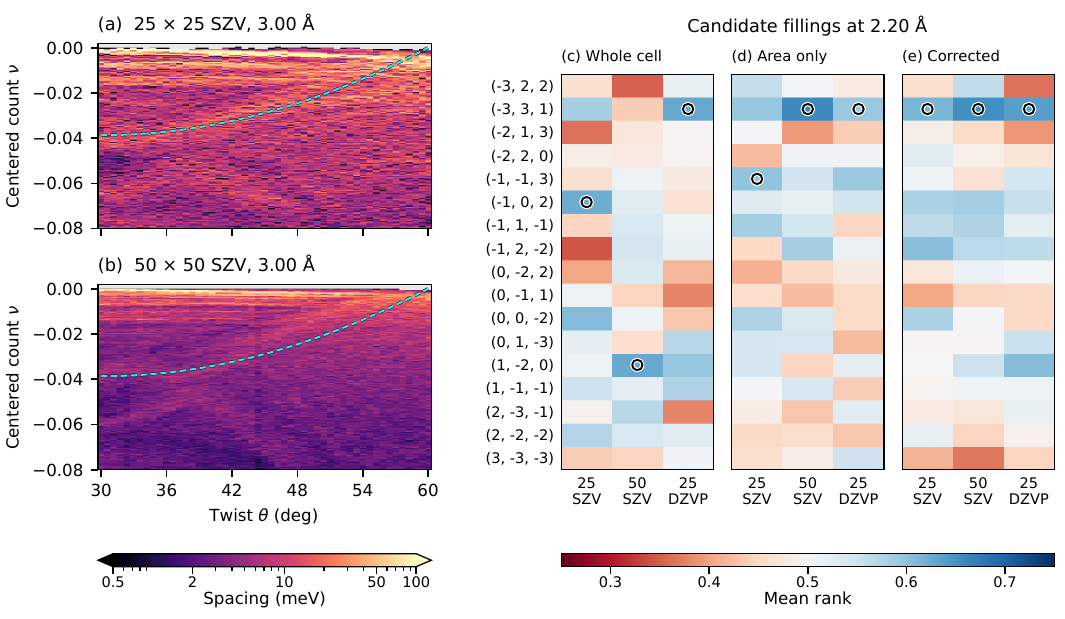}
\caption{DFT level spacings in graphene compared with candidate filling curves. (a,b) Largest spacing in each of 160 bins of the centered count $\nu_j$ at each twist for $d=3.00$~\ang. Both levels lie in $(-4,0]$~eV relative to $\EF$. The logarithmic color scale gives the spacing, gray marks empty bins and the dashed line follows $L_{1,-1,-1}$. (c)--(e) Mean ranks at 2.20~\ang\ for the whole cell, area rescaling alone and subtraction of the exposed sheet followed by rescaling. Rows give $(n,m,k)$ in Eq.~\eqref{eq:ids}. Columns identify the sheet size and basis. Circles mark the highest rank in each column.}
\label{fig:fillings}
\end{figure*}

\section{Level spacings and the exposed sheet}

The spectral distance measures how much weight moves under rotation. To test whether the large level spacings follow specific gap labels, we instead count states without broadening or orbital projection. For the honeycomb TB model, gap labeling gives candidate bulk fillings relative to half filling~\cite{rosa2021,yoshii2023}
\begin{equation}
 L_{n,m,k}(\theta)=\frac{1}{4}\left(n+m\cos\theta+\frac{k}{\sqrt{3}}\sin\theta\right),
 \label{eq:ids}
\end{equation}
where $n,m,k$ are integers and $m$ and $k$ have the same parity. At the coincidence angle $\theta_*=\arccos(11/14)\simeq38.2132^\circ$, the curves $L_{1,0,2}$ and $L_{-1,3,1}$ cross at $3/7$ [Sec.~S7B and Fig.~S9(c)]. The curves have opposite slopes, so state counts on either side of the crossing could distinguish them. Yet for $R=150a$, $d/a=0.97$ and $\xi/a=0.03$, the TB disks give identical counts below $3t$ at two twists equally spaced about $\theta_*$ (Sec.~S7C and Fig.~S10).

Registry matters even without edges. In the periodic TB model at $\theta_*$, the same hopping parameters give an indirect gap of $0.772t$ at this filling. Translating one layer by $a/4$ along $y$ turns the gap into a band overlap of $0.102t$ (Sec.~S7D). Agreement with a filling curve at a single angle thus leaves both the gap label and the persistence of the gap under sliding unresolved.

The DFT spectra do not reach the filling $3/7$. To test candidate curves in the valence window, we count levels relative to neutrality. A cell with $N_{\mathrm C}=N_{\mathrm L}+N_{\mathrm U}$ carbon atoms and $N_{\mathrm H}$ hydrogen atoms has $N_{\mathrm{el}}=4N_{\mathrm C}+N_{\mathrm H}$ valence electrons. We order the levels $u_j$ of both spin channels together relative to $\EF$, starting at $j=1$. The excess count per carbon atom and spin after level $j$ is
\begin{equation}
 \nu_j=\frac{j-N_{\mathrm{el}}}{2N_{\mathrm C}}.
 \label{eq:neutral}
\end{equation}
This recovers the centered filling of a spin-degenerate $\pi$ band if the other occupied bands contribute a constant $N_{\mathrm{el}}-N_{\mathrm C}$ levels throughout the window.

We test 17 filling curves against DFT level spacings in $(-4,0]$~eV. At each eligible twist we rank the largest spacing in a narrow strip around each curve against the maxima for 40 shifted copies. The rank is the fraction of smaller maxima, with ties counting half. We average over twists for each series and take the lowest of these means as the common rank [Sec.~S7E, Eq.~(S11)]. Figure~S11 compares the ranks across all 16 DFT series. At 3.00~\ang\ both sheet sizes favor $L_{1,-1,-1}$ [Fig.~\ref{fig:fillings}(a,b)]. At 2.20~\ang\ the three combinations of cell size and basis favor three different curves [Fig.~\ref{fig:fillings}(c)].

The count $\nu_j$ includes the exposed part of the lower sheet. Assuming equal carbon densities in the two layers, the exposed region contains a fraction $w=(N_{\mathrm L}-N_{\mathrm U})/N_{\mathrm C}$ of all carbon sites. We neglect the interface between regions and estimate the exposed sheet's excess count per carbon atom and spin, $\nu_{\mathrm{mono}}$, from a DFT calculation without the patch [Sec.~S7F, Eq.~(S12) and Fig.~S13(a)]. We evaluate it at the spacing midpoint $\bar u_j=(u_j+u_{j+1})/2$, using each system's own Fermi energy as the reference. The estimated filling in the overlap region is
\begin{equation}
 \widehat\nu_j=\frac{\nu_j-w\,\nu_{\mathrm{mono}}(\bar u_j)}{1-w}.
 \label{eq:exposed}
\end{equation}

At 2.20~\ang, rescaling by area alone, $\nu_j/(1-w)$, improves the best common rank. Only after subtracting the monolayer contribution do all three DFT series favor the same curve, $L_{-3,3,1}$ [Figs.~\ref{fig:fillings}(d,e) and S13(b)]. At the primary strip width, 7 of the 40 shifts in filling match or exceed the corrected rank (Fig.~S12 and Table~S3). The preferred curve depends on the strip width. At 3.00~\ang\ the correction gives no improvement.

\section{Discussion and conclusions}

Compression changes the angular dependence of the spectrum, not just the magnitude of its response. Between 2.55 and 2.20~\ang, the centered DFT spectra become more sensitive to $3^\circ$ rotations and less sensitive to $15^\circ$ rotations in the 4~eV valence window. Both cell sizes show this reversal, which is hidden when all angle pairs are pooled. Extending the window to 7~eV removes the reversal but retains the stronger enhancement at small increments.

In the TB disks, stronger interlayer hopping amplifies the angular response nearly uniformly at fixed site count. In the DFT cells, rotation also changes the patch boundary and coverage. At fixed edge termination, spatially resolved spectra could distinguish interior and boundary contributions. The spectral localizer in CP2K~\cite{KuehneTopology2026} could probe the stability of a local topological index across the patch boundary.

\begingroup\widowpenalty=10000 At 2.20~\ang, all three DFT series favor the same filling curve after the exposed-sheet correction. The choice still depends on the strip width. Neither a large level spacing nor agreement with a candidate curve establishes a bulk gap. In separate work~\cite{bellissardPerspective} we study charge pumping under sliding~\cite{su2020,fujimoto2020} at a different filling and coupling in the periodic TB model of Sec.~S7D.\par\endgroup\vfill

\begin{acknowledgments}
\begin{samepage}
Funded by the Deutsche Forschungsgemeinschaft (DFG, German Research Foundation) -- Project-ID~417590517 -- SFB~1415 (CRC~1415).

The authors gratefully acknowledge the computing time made available
to them on the high-performance computer Otus at the NHR Center
Paderborn Center for Parallel Computing (PC$^2$).
This center is jointly supported by the Federal Ministry of Research,
Technology and Space and the state governments participating in the
\href{https://www.nhr-verein.de/en/our-partners}{National High-Performance
Computing (NHR) joint funding program}.
\par\end{samepage}
\end{acknowledgments}

\smallskip
\paragraph*{Use of Artificial Intelligence.}
The authors used Terok~\cite{Vyskocil2026Terok} in conjunction with \mbox{OpenAI's} GPT-6.3 Astra to assist with software development, data analysis, mathematical exposition, manuscript preparation and consistency checks. The authors take full responsibility for the scientific content of this work.

\smallskip
\paragraph*{Data availability.}
The data and analysis scripts required to reproduce all figures and tables are available in Ref.~\cite{grapheneData}. Section~S8 lists the available DFT inputs.

\smallskip
\paragraph*{Conflicts of Interest.}
The authors declare no conflicts of interest.\par\vfill

\end{document}

\renewcommand{\thesection}{S\arabic{section}}
\renewcommand{\thefigure}{S\arabic{figure}}
\renewcommand{\thetable}{S\arabic{table}}
\renewcommand{\theequation}{S\arabic{equation}}
\title{Supplemental Material for\texorpdfstring{\\}{ }Interlayer coupling controls angular spectral reconstruction in twisted graphene}
\author{Vladislav Efremkin}
\affiliation{Center for Advanced Systems Understanding (CASUS), Conrad-Schiedt-Stra{\ss}e 20, 02826 G\"orlitz, Germany}
\affiliation{Helmholtz-Zentrum Dresden-Rossendorf (HZDR), Bautzner Landstra{\ss}e 400, 01328 Dresden, Germany}
\author{Thomas D. K\"uhne}
\email{tkuehne@cp2k.org}
\affiliation{Center for Advanced Systems Understanding (CASUS), Conrad-Schiedt-Stra{\ss}e 20, 02826 G\"orlitz, Germany}
\affiliation{Helmholtz-Zentrum Dresden-Rossendorf (HZDR), Bautzner Landstra{\ss}e 400, 01328 Dresden, Germany}
\affiliation{Institute of Artificial Intelligence, Technische Universit\"at Dresden, Helmholtzstra{\ss}e 10, 01069 Dresden, Germany}
\author{Emil Prodan}
\affiliation{Department of Physics, Yeshiva University, New York, New York 10016, USA}
\maketitle

\section{Finite patches and periodic cells}

We use density functional theory (DFT) to calculate the electronic density of states (DOS) of a periodic graphene sheet beneath a hydrogen-terminated patch [Fig.~1(a) of the main text]. The lower sheet spans $n_{\mathrm{cell}}\times n_{\mathrm{cell}}$ primitive cells with $n_{\mathrm{cell}}=25$ or 50. Its carbon--carbon distance is $a_{\mathrm{CC}}=1.42$~\ang. For interlayer separation $d$ and in-plane cell length $L=\sqrt{3}n_{\mathrm{cell}}a_{\mathrm{CC}}$, the nominal cell vectors are
\begin{equation}
 \bm A=(L,0,0),\qquad \bm B=(L/2,3n_{\mathrm{cell}}a_{\mathrm{CC}}/2,0),\qquad
 \bm C=(0,0,d+10\,\ang).
\end{equation}
The system repeats in all three directions. The first $N_{\mathrm L}=2n_{\mathrm{cell}}^2$ atoms form the lower sheet at $z=0$. The upper carbon and hydrogen atoms lie at $z=d$. At each twist $\theta$ the patch is cut to avoid overlap with periodic replicas. Its edges and footprint therefore vary with $\theta$ but remain fixed as we change $d$.

\begin{figure}[!htbp]
\centering
\includegraphics[width=0.93\linewidth]{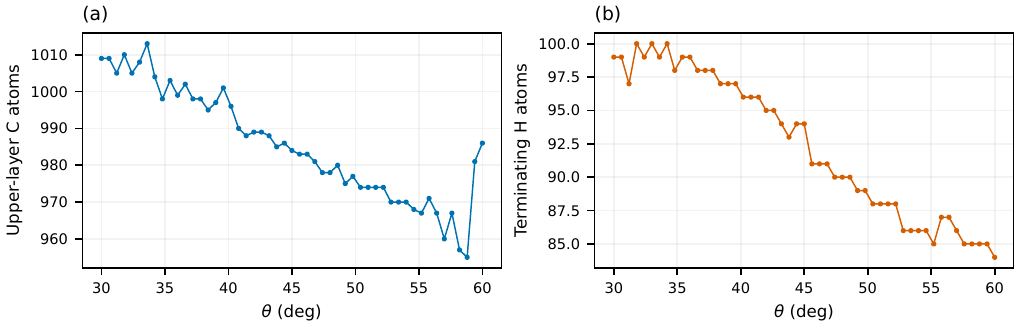}
\caption{Atom counts in the upper patch of the $25\times25$ DFT cells at $d=2.15$~\ang. Panels (a) and (b) show carbon and terminating hydrogen atoms, respectively. The lower sheet contains 1250 carbon atoms at every angle.}
\label{fig:geometry}
\end{figure}

The upper patch contains $N_{\mathrm U}=955$--1013 carbon atoms and $N_{\mathrm H}=84$--100 hydrogen atoms in the smaller cells (Fig.~\ref{fig:geometry}). The corresponding ranges in the larger cells are 3383--3805 and 153--185. We use $f_\theta=N_{\mathrm U}/N_{\mathrm L}$ as a measure of coverage. Equal counts at different twists need not imply equivalent edges. By contrast, the two disks in the tight-binding (TB) model retain their shape and site count at every twist.

\section{DFT calculations and state selection}

We use the Gaussian and plane-wave method in CP2K~\cite{cp2k2020,cp2k2026,CP2KDynamics2026} with the Perdew--Burke--Ernzerhof exchange--correlation functional~\cite{pbe1996}. We combine Goedecker--Teter--Hutter pseudopotentials with molecularly optimized Gaussian basis sets~\cite{uzh2026}. For carbon and hydrogen we use \texttt{GTH-PBE-q4} and \texttt{GTH-PBE-q1}, respectively, from \texttt{GTH\_POTENTIALS}. We keep these potentials fixed and compare a single-zeta valence (SZV) basis with a double-zeta valence basis with polarization (DZVP). For both elements the corresponding entries in \texttt{BASIS\_MOLOPT} are \texttt{SZV-MOLOPT-GTH} and \texttt{DZVP-MOLOPT-GTH}.

We sample each neutral, spin-polarized supercell at $\Gamma$ with spin multiplicity one or two. The five density grids use a cutoff of 300~Ry and a relative cutoff of 40~Ry. The general numerical threshold is $10^{-10}$ and the self-consistent field (SCF) threshold is $10^{-5}$. We use diagonalization with 300 additional orbitals, Broyden mixing with coefficient 0.2 and a history of 10 iterations, and Fermi--Dirac occupations at 300~K. The D3 dispersion correction includes the three-body term and omits the long-range correction~\cite{grimme2010}. It contributes to binding~\cite{lebedeva2017} without changing the electronic potential at fixed positions.

%The bilayer calculations use CP2K 2026.1 except for the $25\times25$ SZV calculation at $d=3.30$~\ang\ and $\theta=49.8^\circ$, which reports CP2K 2026.1.

For each combination of cell size, basis and separation we sample twists from $30^\circ$ to $60^\circ$ in steps of $0.6^\circ$. We retain 793 DFT spectra from calculations that converged and terminated normally with complete, energy-ordered lists of the requested states in both spin channels.

\subsection{Projection and energy scale}

The weights in Eq.~(1) of the main text follow from the coefficient vector $\bm c_{ms}$ of orbital $m$ in spin channel $s$. In the nonorthogonal basis we have
\begin{equation}
 \bm H_s\bm c_{ms}=\varepsilon_{ms}\bm S\bm c_{ms},
 \qquad \bm c_{ms}^\dagger\bm S\bm c_{ms}=1,
 \qquad
 w_{ms}=\sum_{\mu\in P}\left|(\bm S^{1/2}\bm c_{ms})_\mu\right|^2 .
\end{equation}
Here $\bm H_s$ is the Kohn--Sham matrix, $\bm S$ is the positive-definite orbital overlap matrix, $\varepsilon_{ms}$ is an eigenvalue and $P$ is the set of indices $\mu$ for the lower-sheet $p_z$ orbitals in the symmetrically orthogonalized basis~\cite{lowdin1950}. Each lower-sheet carbon contributes one index to $P$ in SZV and two in DZVP. Enlarging the basis thus changes both the projection and the Kohn--Sham orbitals. We also sum all lower-sheet components and separately set every weight to unity to count states of the whole system.

Both spin channels give the same Fermi energy $\EF$ in every retained configuration. We convert the eigenvalues relative to $\EF$ from hartree to electronvolts using 27.211384~eV per hartree. We do not weight the DOS by occupations. The highest energy covered by both spin channels is $u_{\max}=\min_s\max_m(\varepsilon_{ms}-\EF)$. The maps mask energies above $u_{\max}-4\sigma$, where $\sigma=0.020/\sqrt{2}$~eV is the standard deviation of the Gaussian broadening. We normalize each displayed column to its visible maximum. At missing angles we interpolate linearly between the nearest valid columns and retain the mask wherever either neighbor lacks coverage. Orange ticks identify interpolated columns. Neither interpolation nor peak normalization enters the numerical comparisons.

\section{Distances and sensitivity tests}

To compare layer separations at fixed cell size, we use only twists shared by all series of that size [Fig.~3(a,b) of the main text]. Each set contains 43 twists, giving 903 pairs per separation. The two sets share 37 twists.

To evaluate Eqs.~(2) and (3) of the main text, we distribute each spectral weight linearly between adjacent nodes of a uniform grid in $u=E-\EF$ with spacing $h=2$~meV. Convolution with a discrete unit-mass Gaussian of standard deviation $\sigma$ includes a margin of eight standard deviations outside the analysis interval. For the nodes $u_0,\ldots,u_K$ of that interval, the broadened DOS $D_{\theta,d}$ gives the normalized masses $p_j(\theta)$ with trapezoidal weights $b_j$
\begin{equation}
 p_j(\theta)=\frac{b_j D_{\theta,d}(u_j)}
 {\sum_{\ell=0}^K b_\ell D_{\theta,d}(u_\ell)},\qquad
 b_0=b_K=\tfrac12,\qquad b_j=1\ \ (0<j<K).
\end{equation}
At fixed $d$ the cumulative fraction is $F_j(\theta)=\sum_{\ell=0}^j p_\ell(\theta)$. The exact first Wasserstein distance for these discrete distributions~\cite{vallender1974} is
\begin{equation}
 W_d(\theta,\theta')=h\sum_{j=0}^{K-1}|F_j(\theta)-F_j(\theta')| .
\end{equation}
We denote the median over all unordered angle pairs by $\Dspec(d)$. To isolate changes in shape, we translate each distribution from its centroid $\bar u_{\theta,d}=\sum_{j=0}^K u_jp_j(\theta)$ to a common centroid. Linear interpolation on an extended grid preserves the total mass and the translated first moment. We retain the full translated support. Applying Eq.~(S4) on this extended grid gives the centered distance $W_d^{\mathrm c}(\theta,\theta')$, whose median we denote by $\Dspec_{\mathrm c}(d)$. We write $R_{\mathrm c}$ for the ratio of centered medians at a fixed rotation increment, as defined in Sec.~S4.

\begin{table}[htbp]
\centering
\caption{Median Wasserstein distances (meV) between DFT spectra at different twists in the window $[-4,0]$~eV relative to $\EF$. The $p_z$ columns compare lower-sheet spectra before and after centroid alignment. The all-states comparison gives each level equal weight. Both spins are included.}
\label{tab:series}
\small
\begin{tabular*}{0.72\linewidth}{@{\extracolsep{\fill}}rlrrrr}
\toprule
$n_{\mathrm{cell}}$ & Basis & $d$ (\ang) & $p_z$ & All states & $p_z$ centered\\
\midrule
25 & SZV & 3.30 & 27.7 & 23.6 & 19.6 \\
25 & SZV & 3.00 & 32.4 & 27.4 & 28.2 \\
25 & SZV & 2.84 & 39.4 & 31.5 & 33.6 \\
25 & SZV & 2.70 & 41.5 & 33.8 & 35.6 \\
25 & SZV & 2.55 & 41.7 & 36.6 & 38.1 \\
25 & SZV & 2.30 & 50.6 & 52.0 & 39.7 \\
25 & SZV & 2.25 & 55.7 & 60.0 & 38.2 \\
25 & SZV & 2.20 & 58.1 & 65.0 & 38.1 \\
25 & SZV & 2.15 & 51.0 & 57.2 & 39.5 \\
25 & SZV & 2.00 & 49.0 & 54.7 & 42.8 \\
\midrule
25 & DZVP & 2.25 & 41.3 & 42.1 & 35.4 \\
25 & DZVP & 2.20 & 43.0 & 50.6 & 34.3 \\
25 & DZVP & 2.15 & 39.1 & 51.1 & 35.1 \\
\midrule
50 & SZV & 3.00 & 21.0 & 21.7 & 20.2 \\
50 & SZV & 2.55 & 42.1 & 42.1 & 40.1 \\
50 & SZV & 2.20 & 59.2 & 70.9 & 39.1 \\
\bottomrule
\end{tabular*}
\end{table}

In the $50\times50$ DFT cells the median distance between Fermi-referenced spectra increases as the layers approach (Table~\ref{tab:series}). The trend persists when we double the Gaussian width, include all lower-sheet orbitals, omit the two endpoint angles or compare only twists $0.6^\circ$ apart. The energy window matters more. Placing its lower edge at $-3$~eV cuts through a strong valence feature and makes the median at 2.55~\ang\ larger than at 2.20~\ang\ even before centering.

The comparison between cell sizes uses the 43 twists common to all six SZV series at the three shared separations. Matching the patch coverage favors smaller rotation increments, so we compare the spectra at fixed increments below.

\section{Rotation increments and the amplitude test}

For Fig.~4 of the main text we group pairs of DFT spectra by the positive rotation increment $\delta=\Delta\theta=\theta'-\theta$. With $\Theta$ the common angle set and $\Theta_\delta=\{\theta\in\Theta\mid\theta+\delta\in\Theta\}$, Eqs.~(4) and (5) of the main text give
\begin{equation}
 \mathcal W_d(\delta)=\underset{\theta\in\Theta_\delta}{\operatorname{median}}
 W_d(\theta,\theta+\delta),\qquad
 R_{\mathrm F}(\delta)=\frac{\mathcal W_{2.20\,\ang}(\delta)}
                  {\mathcal W_{2.55\,\ang}(\delta)} .
\end{equation}
Replacing $W_d$ by $W_d^{\mathrm c}$ gives the centered median $\mathcal W_d^{\mathrm c}(\delta)$ and ratio $R_{\mathrm c}(\delta)$. These ratios compare medians, rather than taking the median of pairwise ratios.

The 903 pairs in the larger cells span all 50 increments $\delta=0.6^\circ i$, $i=1,\ldots,50$. Each increment samples the same pairs at all three separations. There are 32 pairs at $3^\circ$ and 18 at $15^\circ$. To compare these increments at fixed mean orientation, we retain the eleven midpoints $\bar\theta$ for which both twists $\bar\theta\pm\delta/2$ are available at both increments.

\clearpage
\begin{figure}[!htbp]
\centering
\includegraphics[width=0.88\linewidth]{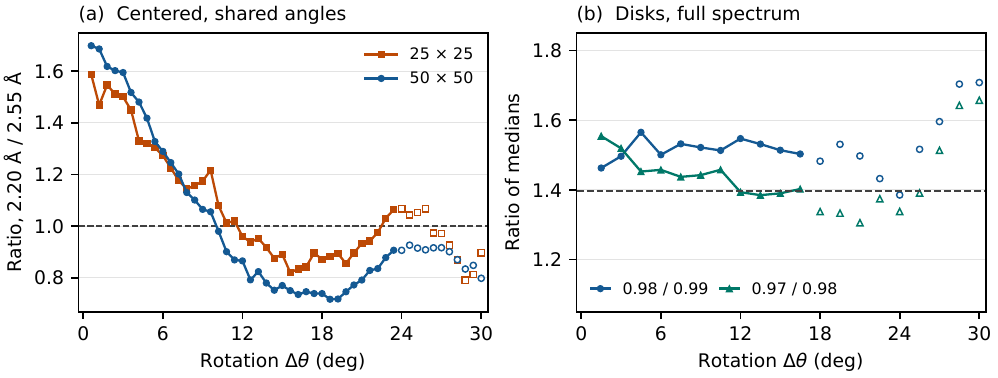}
\caption{Ratios of median distances at fixed rotation increment. (a) Centered ratio $R_{\mathrm c}$ for the lower-sheet $p_z$ spectra from DFT over $[-4,0]$~eV at the 43 angles common to all six SZV series. The dashed line marks unity. (b) Ratios for the full TB spectra of the disks. Each legend entry gives the numerator and denominator separations in units of the bond length. The dashed line is the corresponding ratio of maximum interlayer hoppings, $\exp(1/3)$. Open symbols denote fewer than ten pairs.}
\label{fig:ratio}
\end{figure}

\begin{table}[htbp]
\centering
\caption{Ratio of the median DFT spectral distance at 2.20~\ang\ to that at 2.55~\ang\ in the $50\times50$ SZV cells. Values above unity indicate an enhanced response to rotation upon compression. Unless indicated otherwise, we use lower-sheet $p_z$ weights and the window $[-4,0]$~eV relative to $\EF$.}
\label{tab:ratios}
\small
\begin{tabular*}{0.72\linewidth}{@{\extracolsep{\fill}}lrr}
\toprule
Comparison & $3^\circ$ & $15^\circ$\\
\midrule
$R_{\mathrm F}$, Fermi reference & 1.98 & 1.11\\
$R_{\mathrm c}$, primary window & 1.59 & 0.77\\
$R_{\mathrm c}$, all states & 1.79 & 0.85\\
$R_{\mathrm c}$, $[-3,0]$~eV & 1.50 & 0.90\\
$R_{\mathrm c}$, $[-7,0]$~eV & 2.04 & 1.17\\
$R_{\mathrm c}$, shared midpoints & 1.54 & 0.80\\
\bottomrule
\end{tabular*}
\end{table}

The centered ratios remain on opposite sides of unity at the shared midpoints (Table~\ref{tab:ratios}) and when we omit each twist in turn along with all pairs containing it. We normalize and center each spectrum separately in each energy window. Extending the window to $-7$~eV brings both ratios above unity.

Figure~\ref{fig:ratio} compares the centered DFT ratios for both cell sizes with the ratios for the full TB spectra of the disks. The 21 disk orientations give 20 increments spaced by $1.5^\circ$.

\clearpage
\section{Smaller-cell spectra and basis dependence}

\begin{figure}[!htbp]
\centering
\includegraphics[height=0.72\textheight]{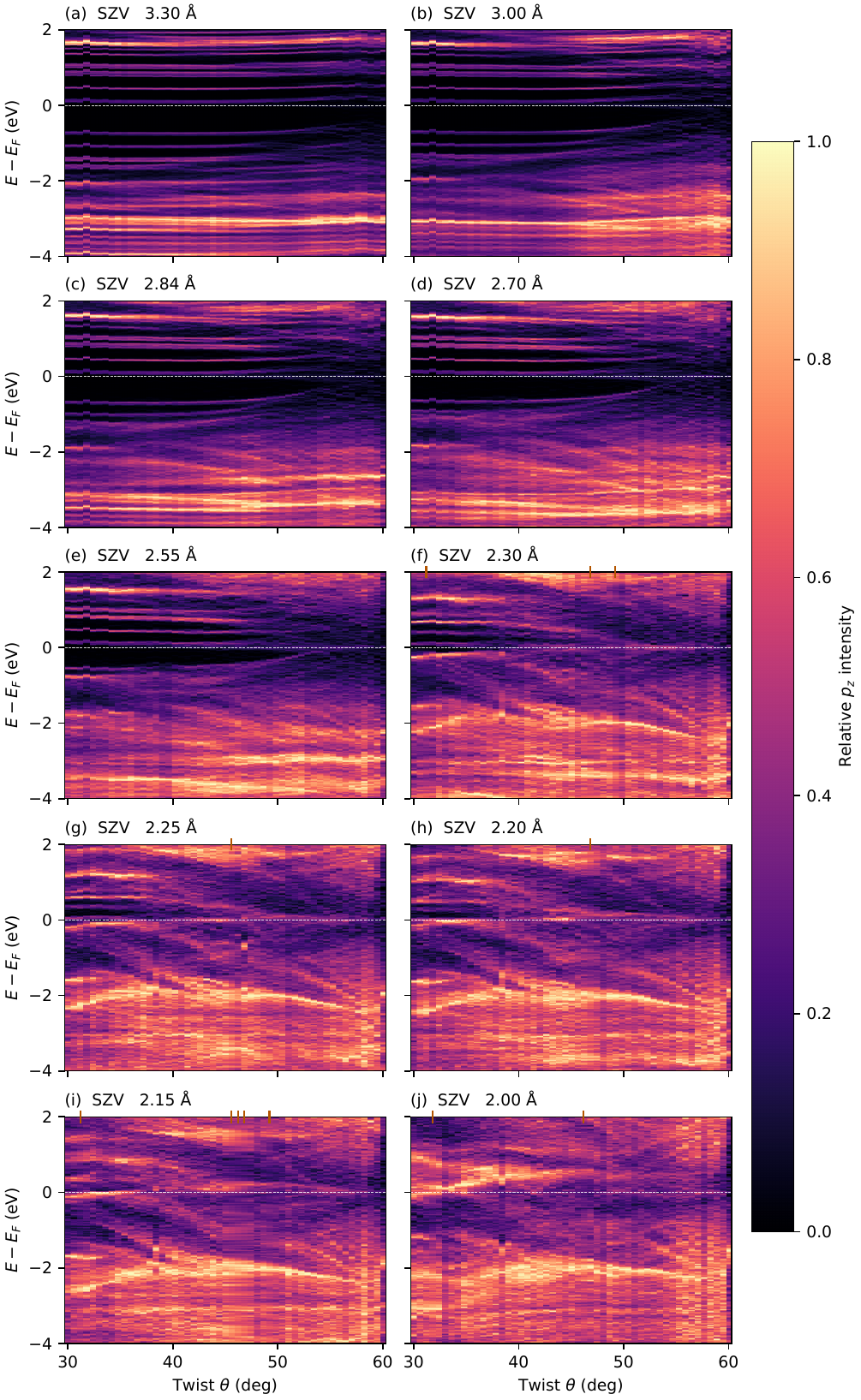}
\caption{Lower-sheet $p_z$ DOS from DFT for the $25\times25$ cells with the SZV basis. Each column includes both spins and is normalized to its peak. Orange ticks mark columns interpolated for display only. Dashed lines mark $\EF$. The energy range shown here lies within the available state range.}
\label{fig:survey}
\end{figure}

\begin{figure}[!htbp]
\centering
\includegraphics[width=0.60\linewidth]{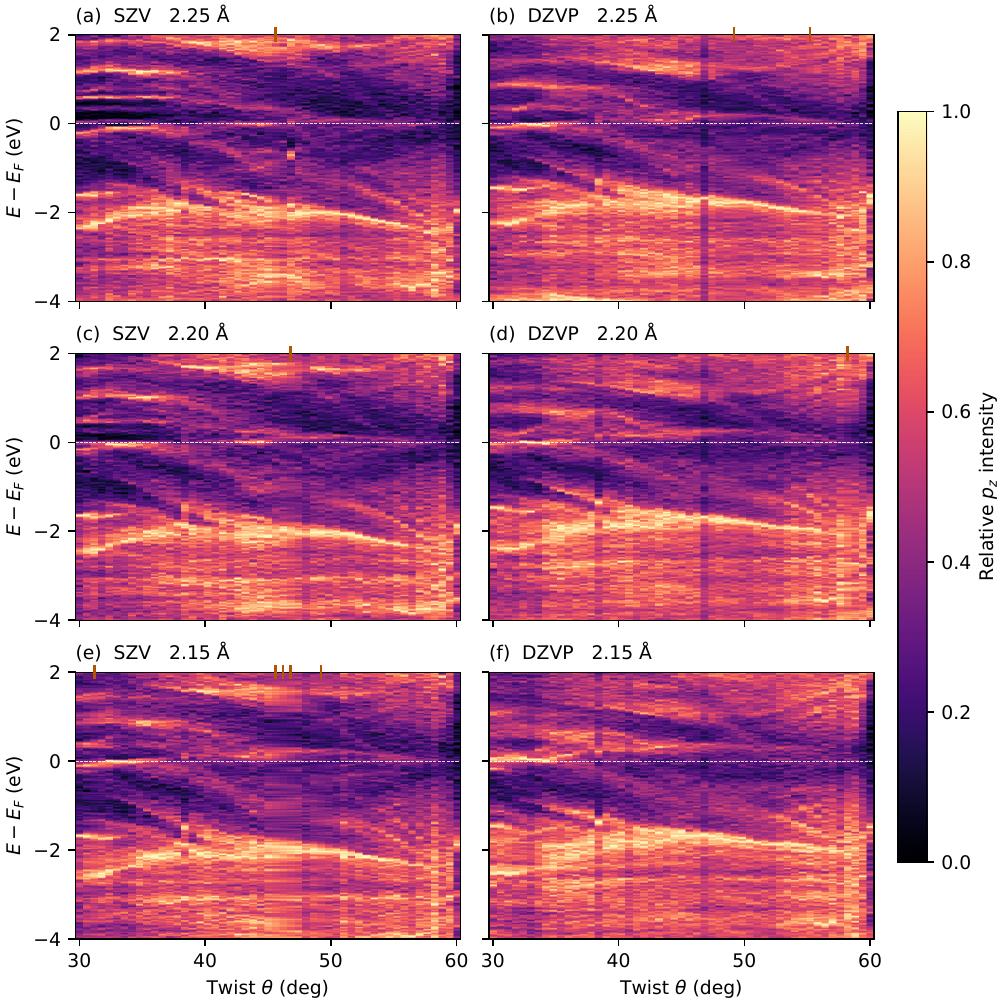}
\caption{Basis dependence of the DFT spectra for the $25\times25$ cells. Each row compares SZV and DZVP at the same separation. The projected weight, normalization and orange ticks follow Fig.~\ref{fig:survey}. The maps show similar dispersing features, although their median spectral distances differ appreciably.}
\label{fig:basis}
\end{figure}

Figures~\ref{fig:survey} and \ref{fig:basis} show the DFT spectra underlying Fig.~3(a) of the main text. In the smaller cells the largest median $p_z$ distance occurs at 2.20~\ang\ for both bases (Table~\ref{tab:series}). The DZVP series covers only the three separations nearest the SZV maximum.

\newpage

\section{Monolayer controls}

\begin{figure}[!htbp]
\centering
\includegraphics[width=0.78\linewidth]{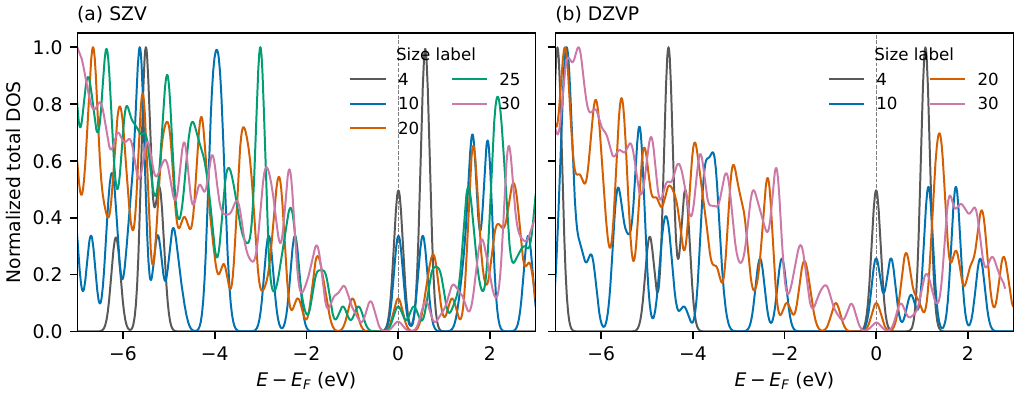}
\caption{Total monolayer DOS from DFT with the SZV (a) and DZVP (b) bases. The curves show how discretization and the choice of basis affect the reference spectra. Each curve retains the energy origin of its own calculation. In (b), the curve labeled 30 ends at $E-\EF=2.806$~eV, the upper limit of its energy grid.}
\label{fig:mono}
\end{figure}

The nine monolayer DOS curves from DFT in Fig.~\ref{fig:mono} illustrate the effects of size and basis choice. They are distinct from the matched references used for the exposed sheet in Sec.~\ref{sec:matched}. We sum the spin channels on their common energy grid, align each curve to its own $\EF$, apply additional Gaussian broadening with a standard deviation of 0.10~eV and normalize to the peak over $[-7,3]$~eV. The structures labeled 4 and 10 contain 32 and 200 carbon atoms. The remaining labels identify spectra for which the exact atom counts are unavailable.

The comparison in Sec.~III~A of the main text distinguishes the sheet from the terminated patch. With a common energy reference and identical broadening, the change in total DOS due to coupling would be
\begin{equation}
 \Delta D(E,\theta,d)=D_{\mathrm{bilayer}}(E,\theta,d)
 -D_{\mathrm{sheet}}^{(0)}(E)-D_{\mathrm{patch}}^{(0)}(E,\theta).
\end{equation}
The superscript $(0)$ denotes isolated components at their actual geometries, including edge termination. Subtracting twice the monolayer DOS would misrepresent the patch and its edge states. The two identical TB disks permit this simpler subtraction. The DFT correction in Sec.~\ref{sec:matched} removes only an estimate of the exposed sheet's contribution and retains the patch and its boundary.

\newpage
\section{State counting and candidate gap labels}

Each TB disk [Fig.~1(b) of the main text] is centered on a carbon site and consists of the sites
\begin{equation}
 P_R=\{\bm r=m_1\bm a_1+m_2\bm a_2+\bm b\mid m_1,m_2\in\mathbb Z,\quad
 \bm b\in\{(0,0),(0,a)\},\ |\bm r|\le R\},
\end{equation}
where $a$ is the nearest-neighbor distance, $\bm a_1=(\sqrt{3}a,0)$ and $\bm a_2=(\sqrt{3}a/2,3a/2)$. Here $R$ denotes the disk radius. A disk of radius $R=25a$ contains 1510 sites. The lower sites are $(\bm r,0)$ and the upper sites $(\mathsf R_\theta\bm r,d)$, where $\mathsf R_\theta$ rotates the plane by $\theta$. Rotation followed by layer exchange maps $\theta$ to $-\theta$ up to a rigid motion. This permits reflection of the disk spectra in the plots. No reflection is used for the DFT cells.

For site positions $\bm x_i$ and $\bm x_j$ define $r_{ij}=|\bm x_i-\bm x_j|$. All off-diagonal hoppings are positive, with prefactor $t_0$ and range $\xi$. We use the nearest-neighbor intralayer hopping $t=\nn=t_0\exp(-a/\xi)$ as the energy unit. The dimensionless Hamiltonian is
\begin{equation}
 (H/t)_{ij}=\begin{cases}
 \exp[(a-r_{ij})/\xi],&i\ne j,\\
 0,&i=j.
 \end{cases}
\end{equation}
The central sites have $r_{ij}=d$, giving Eq.~(6) of the main text. At $\xi/a=0.03$, $t/t_0\simeq3.34\times10^{-15}$. We therefore form $H/t$ directly. For a DOS per site $\rho(E)$ and dimensionless energy $x=E/t$, conservation of weight gives $\widetilde\rho(x)=t\rho(tx)$. A Gaussian of energy width $\sigma_{\mathrm{TB}}$ has width $\sigma_{\mathrm{TB}}/t$ in $x$.

\begin{figure}[!htbp]
\centering
\includegraphics[width=\figwidth]{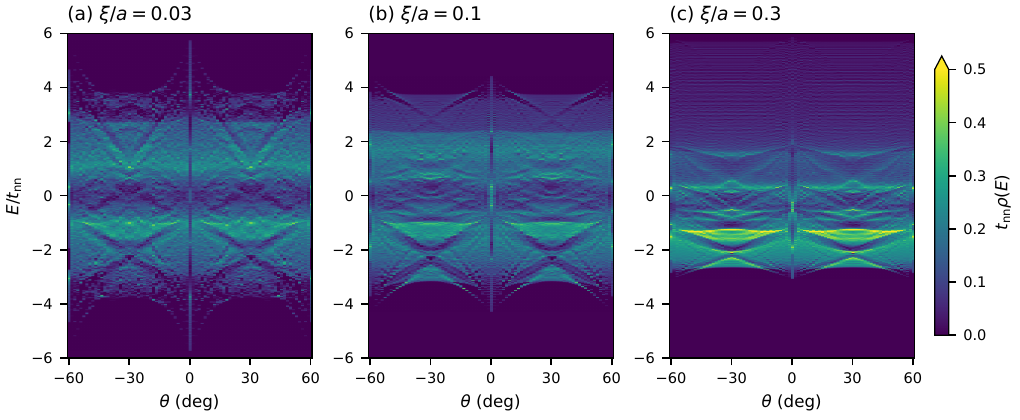}
\caption{Dependence of the TB spectra on the hopping range at $d/a=0.97$. Colors show $t\rho(E)$, clipped at 0.5. The common vertical limits select $-6\le E/t\le6$. The full eigenvalue lists enter the state counts.}
\label{fig:range}
\end{figure}

The TB maps in Fig.~5 of the main text and Fig.~\ref{fig:range} use 41 angles from $0^\circ$ to $60^\circ$ spaced by $1.5^\circ$ and a grid of 2001 energies spanning all eigenvalues for each parameter set. We broaden every level by a normalized Gaussian with standard deviation $\sigma_{\mathrm{TB}}$ equal to one thousandth of that span and divide the sum by the number of sites. Figure~\ref{fig:range} varies $\xi/a$ at fixed $d/a$. This changes the relative hopping amplitudes as well as the energy unit.

\begin{figure}[!htbp]
\centering
\includegraphics[width=0.75\linewidth]{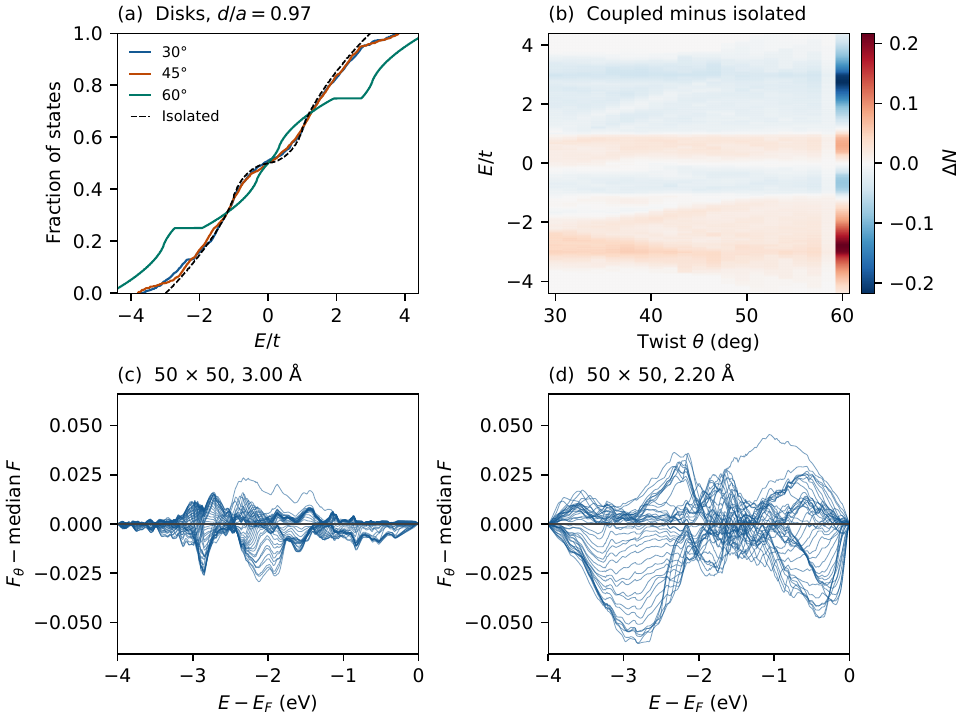}
\caption{Cumulative spectral redistribution. (a) TB state fractions for the coupled disks at three twists and for an isolated disk. (b) TB state fraction for the coupled disks minus that for an isolated disk at $d/a=0.97$ and $\xi/a=0.03$. Positive values indicate more levels below the chosen energy. (c,d) Cumulative DFT weights $F_\theta=F_{\theta,d}$ for the lower-sheet $p_z$ orbitals at 3.00 and 2.20~\ang, respectively, for the 43 common angles of the $50\times50$ cells. Each curve is shown relative to the pointwise median over angles. The weights are normalized within a finite energy window.}
\label{fig:counts}
\end{figure}

For the 21 angles between $30^\circ$ and $60^\circ$, we also evaluate the cumulative fraction of states without broadening. Let $x_j(\theta,d)=\lambda_j(\theta,d)/t$ be the eigenvalues of $H/t$, with $\lambda_j$ as in Eq.~(7) of the main text. For an isolated disk write the corresponding dimensionless eigenvalues as $x_j^{(0)}$. The two cumulative fractions and their difference are
\begin{align}
 N_{\theta,d}(x)&=\frac{1}{3020}\sum_{j=1}^{3020}\mathbf{1}_{x_j(\theta,d)\le x},&
 N_0(x)&=\frac{1}{1510}\sum_{j=1}^{1510}\mathbf{1}_{x_j^{(0)}\le x},\\
 \Delta N_{\theta,d}(x)&=N_{\theta,d}(x)-N_0(x).
\end{align}
Here $\mathbf{1}$ is the indicator function. Two uncoupled disks give $N_0$ because both count and dimension double. The difference vanishes outside the combined spectra. Integrating $|\Delta N_{\theta,d}|$ measures redistribution relative to an isolated disk at fixed twist [Fig.~\ref{fig:counts}(a,b)]. Equation~(7) of the main text compares twists at fixed coupling.

At $\xi/a=0.03$ the median of $\int_{\mathbb R}|\Delta N_{\theta,d}(x)|\,dx$ over twists nearly triples as $d/a$ decreases from 0.99 to 0.97. The median distance between twists also increases upon compression even if we omit both endpoint angles. Both TB comparisons use ordered levels. Figure~\ref{fig:counts}(c,d) instead compares cumulative DFT $p_z$ weights with their median over twists.

\clearpage
\subsection{Unbroadened DFT levels in the graphene cells}

\begin{figure}[!htbp]
\centering
\includegraphics[width=0.82\linewidth]{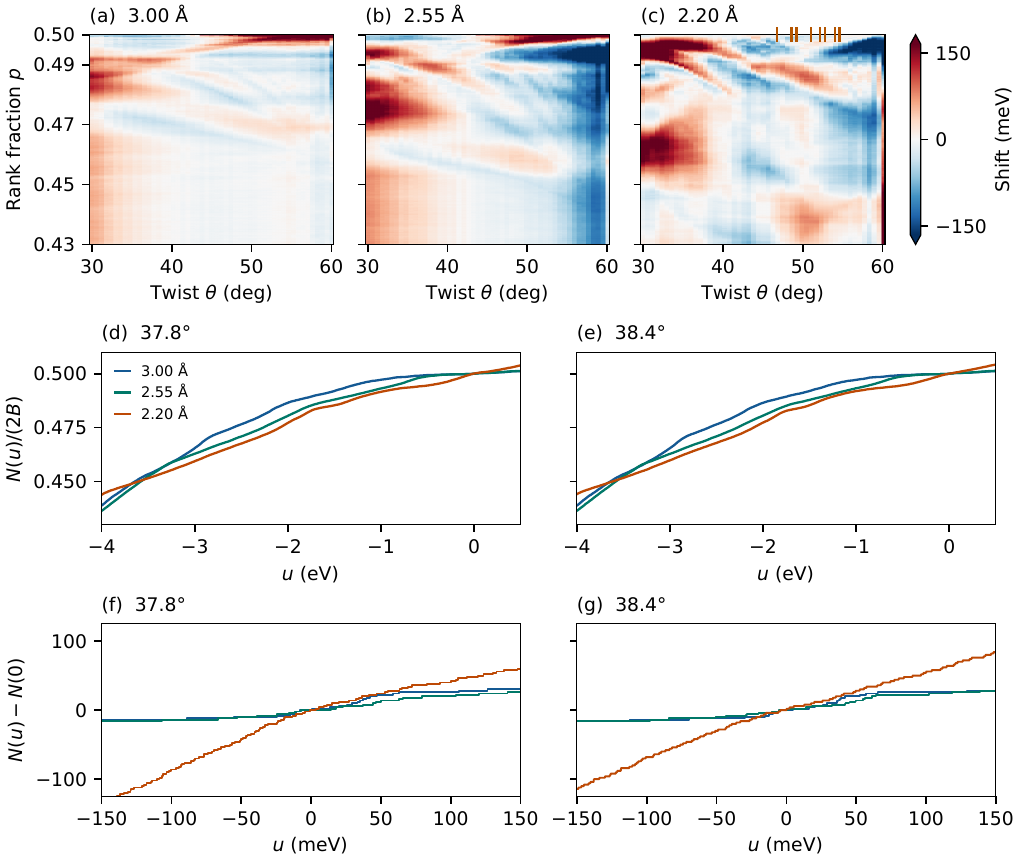}
\caption{Unweighted DFT counts. (a)--(c) Energy at fixed rank relative to its median over the 43 common angles at each separation. The color scale saturates at $\pm165$~meV. Orange ticks mark linear interpolation of energy shifts for display only. (d,e) IDS at the two sampled twists bracketing $38.2132^\circ$. (f,g) Raw counts relative to the count at $\EF$ for the same twists. The colors in (d)--(g) denote the same separations.}
\label{fig:ranks}
\end{figure}

For the larger SZV cells we sort the Kohn--Sham energies of both spins relative to $\EF$ as $u_1\le u_2\le\cdots$. At each angle and separation we count $N(u)=\sum_j\mathbf{1}_{u_j\le u}$ up to the smaller of the two spin cutoffs. The finite-cell integrated density of states (IDS) in Fig.~\ref{fig:ranks} is $N(u)/(2B)$. Here $B=4N_{\mathrm C}+N_{\mathrm H}$ is the number of spatial basis functions for $N_{\mathrm C}$ carbon and $N_{\mathrm H}$ hydrogen atoms. We use the basis dimension rather than the number of printed levels. At rank fraction $p$ the energy is $u_{\lceil 2Bp\rceil}$. We sample 700 equally spaced bin centers between $p=0.43$ and $0.50$.

For Fig.~2(d) of the main text we count levels in $(-\Delta u,\Delta u]$ as $N(\Delta u)-N(-\Delta u)$. At $\Delta u=50$~meV the count at 2.20~\ang\ exceeds those at both larger separations for 40 of the 43 common twists. The same ordering holds for most twists when we halve or double the window. For Fig.~2(e) we take the largest spacing $u_{j+1}-u_j$ with both endpoints in $(-4,0]$~eV.

\clearpage
\subsection{Integer labels and state counts in finite TB disks}

\begin{figure}[!htbp]
\centering
\includegraphics[width=0.76\linewidth]{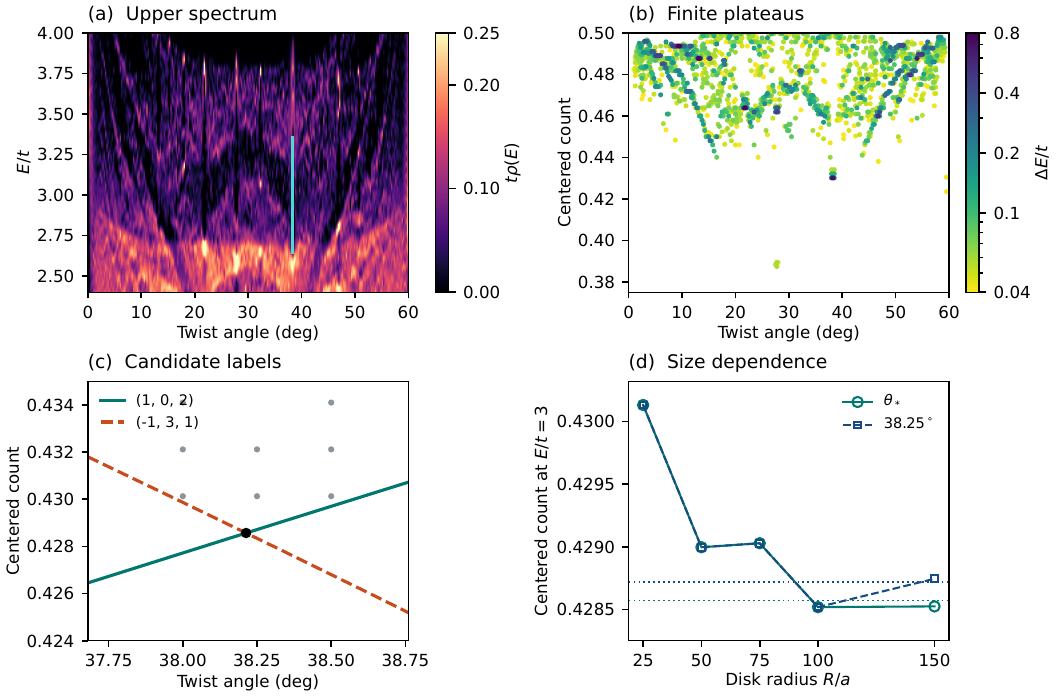}
\caption{State counting in the TB disks at $d/a=0.97$ and $\xi/a=0.03$. (a) Upper part of the DOS for $R=25a$. The vertical segment marks the level spacing at $38.25^\circ$ between levels 2809 and 2810. (b) Centered IDS between consecutive levels separated by $\Delta E\geq0.04t$ with midpoint in the energy range of (a). Color gives the spacing on a logarithmic scale. (c) The same points near two candidate curves labeled by $(n,m,k)$. The black dot marks their intersection. (d) Centered IDS at $E=3t$ for two nearby rotations. Dotted lines indicate the respective values of $L_{1,0,2}$. The symbols coincide through $R=100a$.}
\label{fig:ids}
\end{figure}

At $d/a=0.97$, $\xi/a=0.03$ and $\theta=38.25^\circ$ the disks of radius $R=25a$ show a spacing of $0.706t$ after level 2809 [Fig.~\ref{fig:ids}(a,b)]. We compare this feature with the nearby coincidence angle $\theta_*=\arccos(11/14)\simeq38.2132^\circ$. For disks of radius $R$ we replace 3020 in Eq.~(S9) by the total number of sites $M_R=2|P_R|$. Subtracting $1/2$ from the resulting fraction centers the disk IDS at half filling.

The candidate fillings for bulk gaps follow from the areas spanned by pairs of primitive vectors~\cite{rosa2021,yoshii2023}. The area of a primitive cell in one layer is $A=|\bm a_1\times\bm a_2|$. In units of $A$, the oriented mixed areas $\bm a_i\times\mathsf R_\theta\bm a_j$ generate $2\sin\theta/\sqrt{3}$ and $\cos\theta\pm\sin\theta/\sqrt{3}$ over the integers. With the intralayer area these give $n+m\cos\theta+k\sin\theta/\sqrt{3}$ with $m\equiv k\pmod{2}$. The two honeycomb sites in each of two layers give four orbitals per area $A$. Division by four and absorption of the centering shift into $n$ give Eq.~(8) of the main text. At $\theta_*$ this expression reduces to $(14n+11m+5k)/56$. The triples $(1,0,2)$ and $(-1,3,1)$ both give $24/56=3/7$ [Fig.~\ref{fig:ids}(c)].

The $R=25a$ disk spectra and uncoupled reference also enter Ref.~\cite{bellissardPerspective}. The DOS in Fig.~\ref{fig:ids}(a) uses 241 twists spaced by $0.25^\circ$ and a Gaussian standard deviation of $0.02t$. The IDS in panels (b)--(d) uses no broadening. For ordered levels $x_j$ in units of $t$, each spacing $x_{j+1}-x_j$ gives a plateau at $j/M_R-1/2$. The threshold in panel (b) affects only the display. The number $C_R(x)$ of levels strictly below $x$ equals the number of negative eigenvalues of $H/t-x\bm I$, where $\bm I$ is the identity matrix. No sampled threshold coincides with a level, so the strict count agrees with the inclusive convention of Eq.~(S9) at these thresholds.

For large disks and the periodic TB cell we truncate the hopping at $2.05a$. The omitted sum per row is below $7\times10^{-11}t$ even for the largest disk. We divide the disks into strips of this width so that only adjacent strips couple. Successive Schur complements give the count from the negative eigenvalues of the $1\times1$ and $2\times2$ pivot blocks. The counts agree with direct diagonalization at $R=25a$.

The two twists in Fig.~\ref{fig:ids}(d) give identical counts at $3t$ through $R=100a$. At $R=150a$ the interval $2.8\leq E/t<3.2$ contains only 6 levels at $\theta_*$ but 234 at $38.25^\circ$. Yet at the latter twist the centered IDS at $3t$ still lies within $3\times10^{-5}$ of $L_{1,0,2}$. Agreement with a candidate filling at one energy can thus persist as levels enter the apparent gap.

\subsection{Symmetric offsets about the coincidence angle}

For the TB disks, let $K_R(\eta)$ denote $C_R(3)$ at $\theta=\theta_*+\eta$. At $d/a=0.97$ and $\xi/a=0.03$ we sample offsets between $-0.060^\circ$ and $0.060^\circ$ in steps of $0.005^\circ$ and add $\pm0.080^\circ$ for $R/a=50,75,100,150$. For the two largest radii we include $\eta=\pm(38.25^\circ-\theta_*)$. We count levels below $2.90t$, $2.975t$, $3t$, $3.025t$ and $3.10t$.

\begin{figure}[!htbp]
\centering
\includegraphics[width=0.70\linewidth]{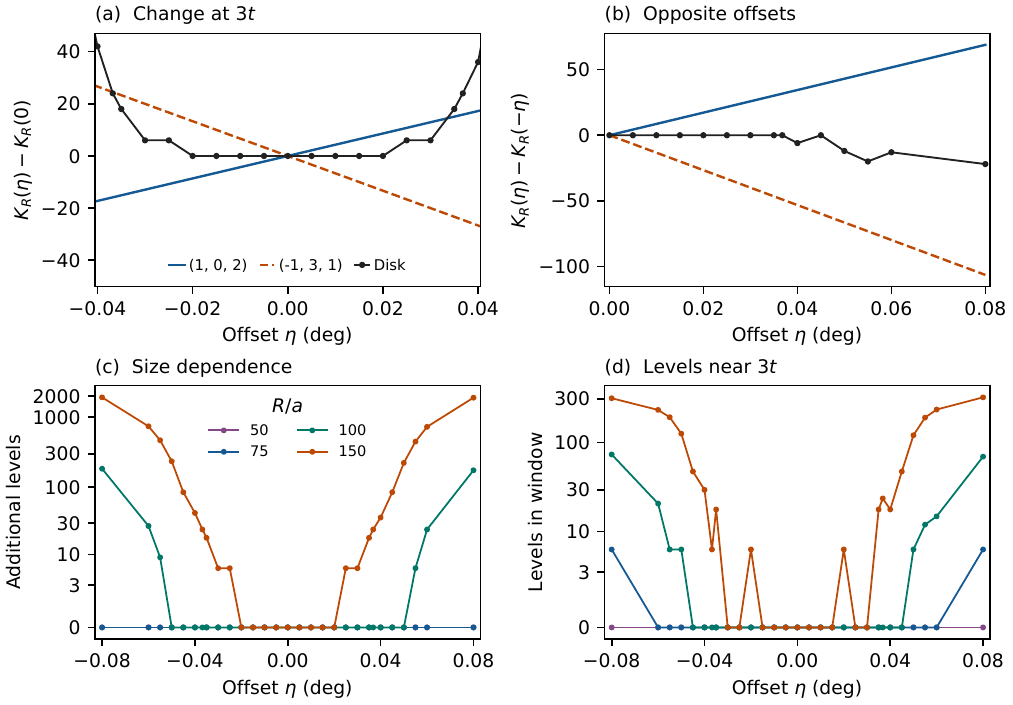}
\caption{Angular test of the two candidate labels using TB state counts. (a,b) Counts for $R=150a$ relative to the coincidence angle and to the opposite offset, respectively. The blue and orange curves give the corresponding differences of $L_{n,m,k}$ multiplied by $M_R$. (c) Change from the count at $\eta=0$ for all four radii. (d) Levels between $2.975t$ and $3.025t$. Panels (c,d) use the same colors and show counts $y$ on axes spaced as $\log_{10}(1+y)$.}
\label{fig:offsets}
\end{figure}

The candidates $(1,0,2)$ and $(-1,3,1)$ have opposite slopes at $\theta_*$. The difference $K_R(\eta)-K_R(-\eta)$ cancels any angle-independent offset. At $R=150a$ the two curves predict differences of $+31.7$ and $-49.0$ levels between $38.25000^\circ$ and $38.17642^\circ$ [Fig.~\ref{fig:offsets}(b)]. We find 101\,053 levels below $3t$ at both angles. Neither slope accounts for the counts on both sides of $\theta_*$.

The equal counts conceal a difference in the spectra. At $R=150a$ the interval from $2.975t$ to $3.025t$ contains 6 levels at $38.17642^\circ$ and 24 at $38.25000^\circ$ [Fig.~\ref{fig:offsets}(d)]. It remains empty at all sampled offsets with $|\eta|\leq0.015^\circ$.

\subsection{Periodic TB model at the coincidence angle}

At $\theta_*$ the common translations $-\bm a_1+3\bm a_2$ and $-3\bm a_1+2\bm a_2$ are the rotations of $\bm a_1+2\bm a_2$ and $-2\bm a_1+3\bm a_2$. The cell has area $7A$ and contains 28 orbitals. We use the same cell and initial registry as in Ref.~\cite{bellissardPerspective}. Filling 26 bands gives $26/28-1/2=3/7$. We define the signed indirect gap as the minimum of band 27 minus the maximum of band 26. The uniform momentum meshes include the zone center and have $q=48,96,192$ points per reciprocal direction. At $d/a=0.99$ the apparent positive separation of $0.0015t$ on the coarsest mesh becomes negative on both finer meshes. We report the $q=192$ values below.

At $d/a=0.99$ bands 26 and 27 overlap by $0.009t$. Reducing $d/a$ to 0.98 and 0.97 opens indirect gaps of $0.057t$ and $0.772t$, respectively. At $d/a=0.97$ a translation of the upper layer by $a/4$ along $y$ restores an overlap of $0.102t$. Thus the registry can close the gap at fixed separation and filling.

To check the sign between mesh points, let $\bm u_{ij\ell}$ denote the in-plane displacement from site $i$ to the image of site $j$ in cell $\ell$ in fractional cell coordinates and $h_{ij\ell}$ the corresponding hopping in units of $t$. Including the basis positions in the Bloch phases bounds each band-edge error in these units by $(\pi/q)\max_i\sum_{j,\ell}|h_{ij\ell}|\|\bm u_{ij\ell}\|_1$. Here $\|\cdot\|_1$ is the sum of absolute coordinate values. The bound follows from the maximum absolute row sum of the change in the Bloch matrix on moving to the nearest mesh point. At $q=192$ the error is below $0.017t$ per edge for both positive gaps. The maximum reduction of either gap is therefore less than $0.034t$, below even the smaller sampled gap of $0.057t$. A negative separation already establishes band overlap on the sampled mesh.

\subsection{Comparing DFT level spacings with candidate fillings}
\label{sec:targets}

For each of the 793 DFT spectra we count levels of both spins up to their common energy cutoff. Equation~(9) of the main text assigns the spacing $u_{j+1}-u_j$ to the excess count $\nu_j=(j-N_{\mathrm{el}})/(2N_{\mathrm C})$, with $j$ starting at one and $N_{\mathrm{el}}=4N_{\mathrm C}+N_{\mathrm H}$. For SZV, $B=N_{\mathrm{el}}$ and hence $\nu_j=(B/N_{\mathrm C})[j/(2B)-1/2]$ in the notation of Fig.~\ref{fig:ranks}. With DZVP the basis dimension increases but $N_{\mathrm{el}}$ does not. The available levels do not reach the crossing at $3/7$. We retain spacings with both endpoints in $(-4,0]$~eV and use the unbinned values throughout. Figure~6(a,b) of the main text shows the binned spacings at 3.00~\ang.

Subtracting the neutral count leaves the contribution of the exposed lower sheet. Assuming equal carbon densities in both layers, the exposed fraction of all carbon sites is $w=(1-f_\theta)/(1+f_\theta)$ with $f_\theta$ from Sec.~S1. Its share of the spectral weight need not equal $w$.

\begin{figure}[!htbp]
\centering
\includegraphics[width=0.72\linewidth]{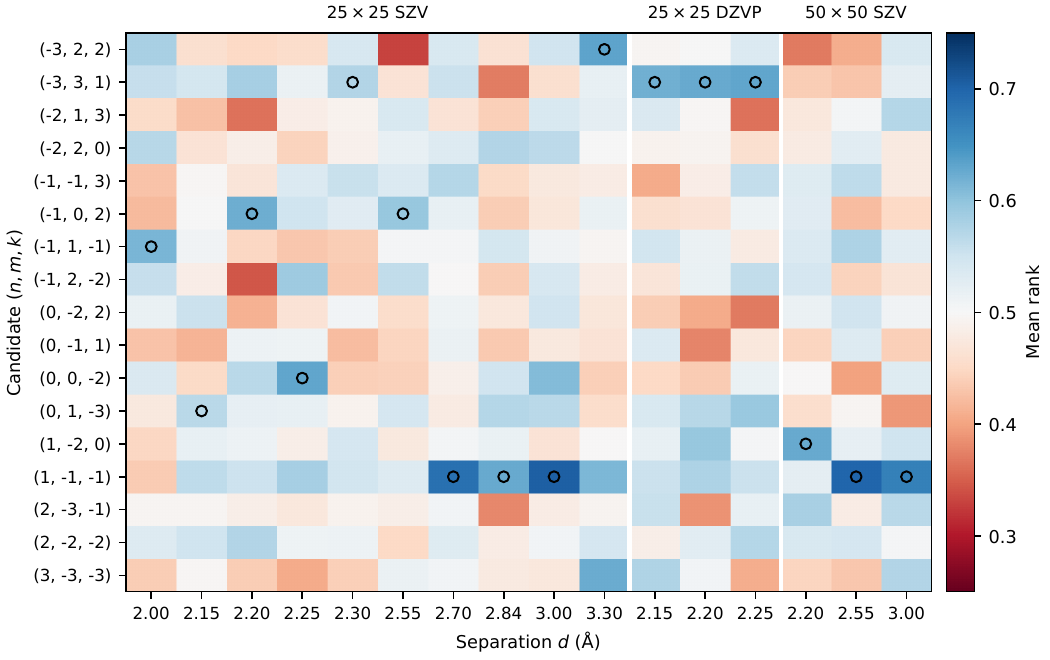}
\caption{Mean rank of each curve against 40 shifts. Blue indicates larger DFT level spacings near the unshifted curve. Circles mark column maxima. White lines separate cell sizes and bases.}
\label{fig:label_scores}
\end{figure}

We start from the 37 angles common to all 16 DFT series. Of the triples in Eq.~(8) of the main text we take the 168 with $|n|,|m|,|k|\leq3$ and $(m,k)\ne(0,0)$. For each integer shift $r=-20,\ldots,20$ we center a strip at the level index
\begin{equation}
 j_r=\left\lfloor N_{\mathrm{el}}+2N_{\mathrm C}\left[L_{n,m,k}(\theta)+r/1000\right]\right\rfloor .
\end{equation}
We take the largest spacing with $j_r-b<j\leq j_r+b$, where $b$ is $N_{\mathrm C}/1000$ rounded to the nearest integer. This holds the full width in $\nu$ near $10^{-3}$. For a given curve we keep an angle only if even the doubled strips fit inside the energy window for all shifts and series. Requiring at least 19 angles leaves 17 curves with 20 to 33 angles each.

At each twist we rank each maximum against the other 40, counting the fraction of smaller maxima plus half the fraction of ties. We average over eligible twists for each curve and series (Fig.~\ref{fig:label_scores}). The common rank of a curve is the lowest of these means across the series compared. At each shift we select the curve with the highest common rank. We compare the two SZV cell sizes at 3.00, 2.55 and 2.20~\ang\ and the two bases in the smaller cell at 2.15, 2.20 and 2.25~\ang.

\begin{figure}[!htbp]
\centering
\includegraphics[width=0.91\linewidth]{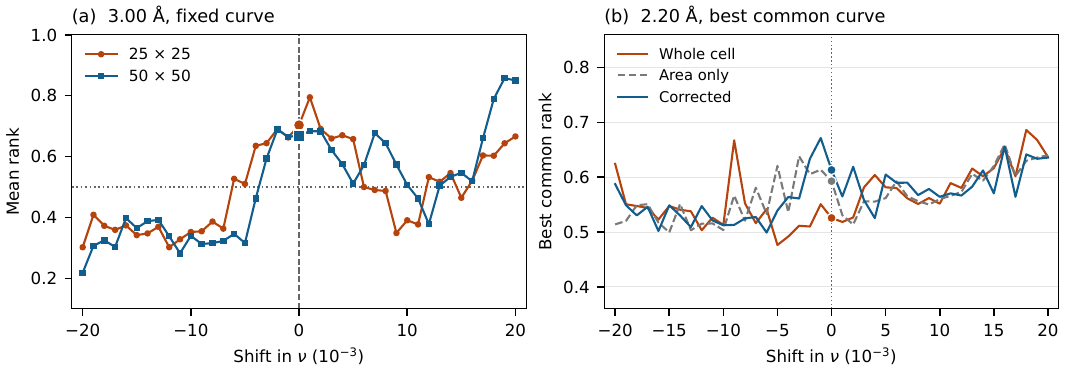}
\caption{DFT level-spacing ranks under shifts in filling. (a) Mean rank of $L_{1,-1,-1}$ over 27 common twists at 3.00~\ang. The dotted line marks the average over shifts. (b) Best common rank at 2.20~\ang\ for the three counting schemes in Fig.~6(c)--(e) of the main text. At each shift we take the lowest rank across the three series for each curve, then the largest of these minima. Larger symbols mark zero shift.}
\label{fig:shifts}
\end{figure}

At 3.00~\ang\ both sizes favor $L_{1,-1,-1}$ over 27 twists [Fig.~\ref{fig:shifts}(a)]. With $2b$ spacings per strip, 6 of the 40 shifts match or exceed the best unshifted rank. That number rises to 16 if we also select the best of the six pairs of series at each shift. For the original pair, narrowing the strip to two spacings weakens the preference for the unshifted curve, whereas doubling its width strengthens it.

A separate test probes the angular order of the fillings. At each twist we rank the maximum in the unshifted $2b$ strip against the maxima at the other eligible fillings on the same curve. We then permute the fillings among twists, restricting the same random ordering to the eligible twists of each curve. After selection over curves and the six pairs, only 2 of 999 permutations match or exceed the observed rank. Permuting ten $3^\circ$ blocks while preserving angular order within each block raises this count to 74, illustrating the effect of correlations between nearby angles.

\subsection{Matched monolayers and the exposed area}
\label{sec:matched}

For the DFT reference we remove the upper patch and its terminating hydrogen atoms, retaining the lower sheet, cell vectors and settings of Sec.~S2. The lower sheet is independent of twist within each series, but the cell height $d+10$~\ang\ varies with separation. We use the $30^\circ$ geometry of each series and one additional $25\times25$ SZV reference to match the outer SCF cycle at $49.8^\circ$ and 2.15~\ang.

Let $u_{ms}^{(1)}$ be the isolated-sheet levels relative to that sheet's Fermi energy and $\Phi$ the standard normal cumulative distribution function. With $N_{\mathrm L}=2n_{\mathrm{cell}}^2$ lower carbon atoms the smoothed excess count per carbon and spin is
\begin{equation}
 \nu_{\mathrm{mono}}(u)=\frac{1}{2N_{\mathrm L}}\left[\sum_{m,s}
 \Phi\!\left(\frac{u-u_{ms}^{(1)}}{\sigma_1}\right)-4N_{\mathrm L}\right],
 \qquad \sigma_1=0.10~\mathrm{eV}.
 \label{eq:monocount}
\end{equation}
Both spins enter with unit weight. We evaluate this function at the midpoint $\bar u_j=(u_j+u_{j+1})/2$ of each bilayer spacing. The sheet and bilayer energies are each measured relative to their own Fermi level. We smooth only the reference count.

Equation~(10) of the main text treats the exposed $N_{\mathrm L}-N_{\mathrm U}$ carbon sites as part of an isolated sheet and normalizes the remaining count by the $2N_{\mathrm U}$ sites in the overlap region. Area rescaling alone gives $\nu_j/(1-w)$. Subtracting the monolayer contribution before rescaling gives $\widehat\nu_j$. Hybridization at the patch boundary and charge redistribution can limit this approximation.

Since $\widehat\nu_j$ need not increase with $j$, we sort the spacings by their assigned counts and take the $b$ nearest on each side of the target, including equality on the lower side. For the whole cell this recovers the $2b$ strip of Sec.~\ref{sec:targets}. Requiring all shifted strips to fit inside the energy window leaves 454 combinations of curve and twist common to the three assignments. Doubling the strip width excludes one additional combination.

\begin{figure}[!htbp]
\centering
\includegraphics[width=0.93\linewidth]{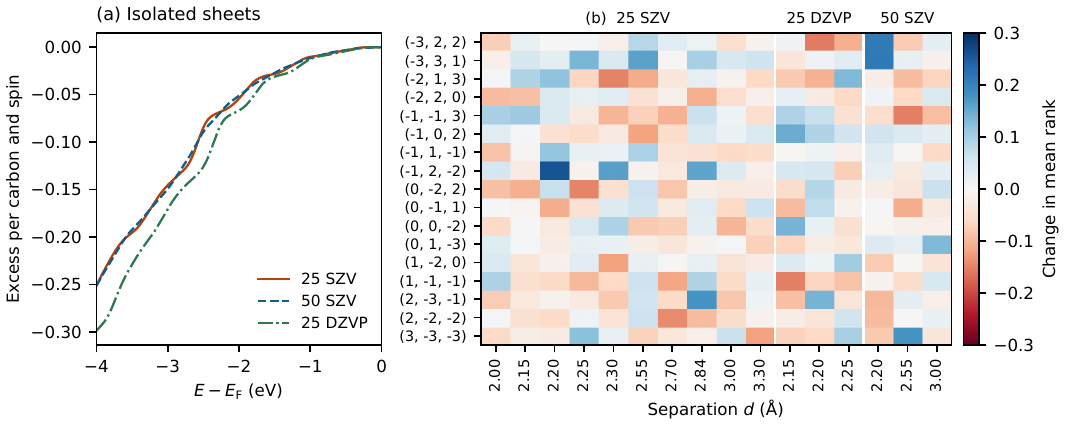}
\caption{Monolayer correction to DFT state counts. (a) Excess counts of the isolated sheets for the cells at 2.20~\ang\ [Eq.~\eqref{eq:monocount}]. (b) Mean rank after subtraction and rescaling minus the whole-cell rank for each unshifted curve. Both ranks use the same subset of angles from Fig.~\ref{fig:label_scores}. White lines separate cell sizes and bases.}
\label{fig:sheet_survey}
\end{figure}

\begin{table}[!htbp]
\centering
\caption{Filling curves with the highest common rank for DFT level spacings. We compare both SZV cell sizes at 3.00~\ang\ and include the smaller DZVP cell as a third series at 2.20~\ang. The common rank is the lowest mean rank across the series. The last column counts how many of the 40 shifts match or exceed the unshifted result after reselecting the best curve.}
\label{tab:sheet}
\small
\begin{tabular*}{0.94\linewidth}{@{\extracolsep{\fill}}rlccrr}
\toprule
$d$ (\ang) & Counting scheme & Spacings per strip & $(n,m,k)$ & Rank & Shifts\\
\midrule
3.00 & Whole cell & $2b$ & $(1,-1,-1)$ & 0.669 & 6\\
3.00 & Monolayer subtraction & $2b$ & $(1,-1,-1)$ & 0.648 & 6\\
\midrule
2.20 & Whole cell & $2b$ & $(2,-2,-2)$ & 0.526 & 31\\
2.20 & Area rescaling only & $2b$ & $(-3,3,1)$ & 0.593 & 12\\
2.20 & Monolayer subtraction & $2b$ & $(-3,3,1)$ & 0.613 & 7\\
\midrule
2.20 & Monolayer subtraction & $2$ & $(-1,0,2)$ & 0.585 & 9\\
2.20 & Monolayer subtraction & $4b$ & $(-3,3,1)$ & 0.697 & 1\\
\bottomrule
\end{tabular*}
\end{table}

At 3.00~\ang\ monolayer subtraction leaves the preferred curve and the number of competing shifts unchanged (Table~\ref{tab:sheet}). At 2.20~\ang\ area rescaling alone gives $L_{-3,3,1}$ the highest common rank [Fig.~\ref{fig:shifts}(b)], but the smaller SZV cell still favors a different curve. Subtracting the monolayer contribution brings all three series into agreement [Fig.~\ref{fig:sheet_survey}(b)]. In each series $L_{-3,3,1}$ now has the highest mean rank, evaluated over the same 30 twists.

At 2.20~\ang\ changing the reference broadening or shifting the reference energy by $\pm0.10$~eV affects the common rank but leaves $L_{-3,3,1}$ in first place. A strip containing only two spacings selects a different curve. In the separate angular test of Sec.~\ref{sec:targets}, 5 of 999 individual permutations and 24 of 999 block permutations match or exceed the corrected common rank at the primary width.

\section{Data and reproducibility}

The archive~\cite{grapheneData} includes DFT and TB spectra, scripts for all figures and tables, 808 bilayer DFT inputs with geometries and instructions for generating 17 matched monolayers (Sec.~\ref{sec:matched}). For Fig.~\ref{fig:mono} only the spin-resolved DOS is available. Without the bilayer restarts, atomic initial densities may yield a different spin solution.